\documentclass[9pt,twocolumn,twoside]{researcharticle}

\templatetype{researcharticle}

\graphicspath{{figures/}}
\setboolean{displaywatermark}{false}
\makeatletter
\patchcmd{\@maketitle}{\put(28.9,9.05){\color{typecol}\sffamily\bfseries\footnotesize RESEARCH ARTICLE}\put(102,3.55){\color{gray80}{\rule{0.5pt}{16pt}}}\put(110,9.05){\@articletype}}{{\color{typecol}\sffamily\bfseries\footnotesize PREPRINT}}{}{\errmessage{arXiv version: article type}}
\fancypagestyle{firststyle}{\fancyhf{}\fancyfoot[R]{\footerfont\textbf{\thepage} \textbf{of} \textbf{\pageref*{LastPage}}}\fancyfoot[L]{\footerfont Sharqi \textit{et al.}}}
\newcommand{\silabel}[2]{\def\@currentlabel{#1}\phantomsection\label{#2}}
\makeatother
\newcolumntype{L}[1]{>{\raggedright\arraybackslash}p{#1}}
\newcommand{\SIref}[1]{\ref{SI-#1}}
\newcommand{\SIlink}[2]{\emph{Appendix}, #1~\ref{SI-#2}}

\begin{document}

\title{From graph science to damage-tolerant design of lattice structures}

\author[a]{Bilal Sharqi}
\author[b]{Itai Silber}
\author[a]{Carlos E.~S. Cesnik}
\author[b]{Nicholas A. Kotov}

\affil[a]{Department of Aerospace Engineering, University of Michigan, Ann Arbor, MI 48109}
\affil[b]{Department of Chemical Engineering, University of Michigan, Ann Arbor, MI 48109}

\leadauthor{Sharqi}

\significancestatement{Lattices of slender struts carry loads in bone, shoe soles, implants and aircraft. Disordered lattices, whose members follow no repeating pattern, are hard to design by intuition, and verifying that a lattice survives damage under every load requires thousands of simulations. This work treats a loaded lattice as a flow network, using the mathematics of current in a circuit or heat in a conductor. Graph tools built on this view find load paths, flag the damage that matters and propose designs at low cost, while finite element analysis verifies the structural integrity of every design. In a wingbox example, the graph tools took over most of the finite element work, which made the screening of many candidate lattices affordable.}

\correspondingauthor{Corresponding authors' e-mails: bilalsh@umich.edu, silber@umich.edu, cesnik@umich.edu, kotov@umich.edu}


\begin{abstract}
Architected lattices are increasingly used in shoe midsoles, bone implants and aircraft structures, whose members follow an ordered pattern or a disordered one with no repetition. Designing a lattice that tolerates damage is costly because every damage must be simulated under every load with the finite element method, and the behavior of a disordered lattice is hard to anticipate. This study treats a loaded lattice as a flow network governed by the same mathematics as electrical, thermal and diffusive networks. Current fed in where the loads act shows the load paths, the electrical resistance rises when damage cuts a path, and a simplified mechanical model on the same graph provides the member forces. These graph tools search the design space, while finite element analysis verifies the structural integrity of every design. The process is evaluated on an aircraft wingbox with two ordered lattices and one disordered lattice, under loads representative of a light aircraft. The graph tools flagged more than 99\,\% of the damage cases that cause failure, and only the flagged cases needed finite element analysis. In four design studies, the graph tools took over most of the finite element work, and the optimized designs stayed within 2\,\% of the mass of the finite element designs or were lighter. The time saved is largest where many structures are analyzed, such as every damaged version of a design or every candidate lattice. Since the process is modular, the structure, the loads and the damage model can each be replaced.
\end{abstract}

\dates{December 20, 2026}

\maketitle
\thispagestyle{firststyle}
\ifthenelse{\boolean{shortarticle}}{\ifthenelse{\boolean{singlecolumn}}{\abscontentformatted}{\abscontent}}{}

\Firstpage

\dropcap{L}attices of slender struts carry load with little material, in trabecular bone and plant tissue as in engineered foams \cite{Ashby2006}, and additive manufacturing now allows printing them into shoe midsoles, orthopedic implants, aircraft structures and mechanical metamaterials \cite{Fleck2010,Zolfagharian2021,Wang2016,Jenett2017}. Lattices can also be graded or disordered, with no repeating pattern. Lattices built like the grains of a crystal have shown a higher tolerance to damage \cite{Pham2019}, and the many load paths of a lattice suit parts that must keep their function after damage, which is the fail-safe requirement of aircraft structures \cite{FAA25571,Stolpe2019}. However, designing a lattice that tolerates damage is costly. Each candidate lattice has to be analyzed under every load case (one loading condition, such as a maneuver or a gust) and in every damaged state (the lattice after one damage), and each of these combinations requires a new simulation with the finite element method (FEM). As a consequence, a wing with hundreds of load cases and hundreds of joints needs thousands of FEM analyses before one design is accepted, and a disordered lattice, whose behavior is hard to predict by intuition, needs even more.

Graph science offers a cheaper view of the same structures, and several groups have applied it to lattices and networks. Network measures have been tested as forecasts of where disordered lattices fail, although their success depends on the disorder \cite{Berthier2019,Pournajar2022}. Graph measures have also been used to predict the forces in granular packings \cite{KollmerDaniels2019}, trace stress through complex strut lattices \cite{ReyesMartinez2025}, analyze disordered trusses \cite{Fancher2025} and locate the fracture-prone regions of disordered metamaterials so that they can be reinforced \cite{Liu2025}. Graph models have further been used to catalog cellular structures \cite{Lumpe2021}, tune mechanical networks \cite{Rocks2017} and guide the design of conductive\Parasplit nanowire coatings \cite{Wu2025}, while machine learning has been used to design truss metamaterials, lattice materials and frames through their graphs \cite{Bastek2022,Dold2023,Yang2025}. The closest of these studies to the present work is GraphDGM \cite{Yang2025}, a graph diffusion model trained on 40,000 frames analyzed with the FEM, for one load case and with no failure or damage requirement. While these efforts show the promise of graph science, most of them analyze, explain, tune or reinforce a given network. To our knowledge, graph tools have not yet been carried through the design of a load-bearing lattice structure as one process, from the layout of its cells and the areas of its members to the many load cases and the damage it must tolerate, with a structural analysis that verifies each design.

\begin{figure*}[t!]
\centering
\includegraphics{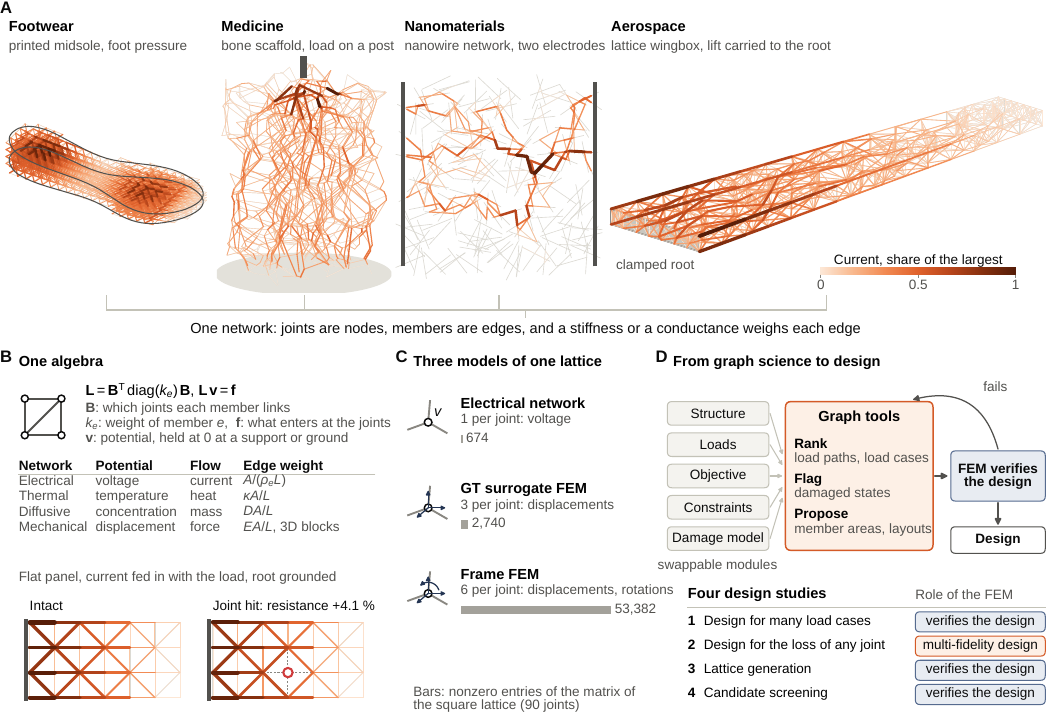}
\caption{A loaded lattice can be read as a flow network. (\emph{A}) One current solve shows where the load travels in a midsole, a bone scaffold, a nanowire network and a wingbox. The midsole, the bone scaffold and the nanowire network are drawn for illustration. (\emph{B}) Electrical, thermal, diffusive and mechanical networks are described by the same matrix, the graph Laplacian, which records which joints are connected and how strongly. A tool developed for one kind of network, such as the update of the electrical resistance after the loss of a member, can therefore be applied to a lattice. The current stands in for the load paths, and the member forces also need the direction of each member. (\emph{C}) The graph models are much smaller than the frame FEM. The graph models have one or three degrees of freedom per joint, against six in the frame FEM, and their matrices hold a small fraction of the nonzero entries of the frame FEM matrix. The number of nonzero entries sets the cost of a solve, so this is the first reason the graph models are fast. (\emph{D}) The graph tools search the design space rapidly, and the FEM verification ensures structural integrity. In three of the four design studies the FEM verifies a design that the graph tools have completed, and in the design for the loss of any joint the FEM also corrects the physics that the graph models lack, which is a multi-fidelity design.}
\label{fig:network}
\end{figure*}

The link between networks and structures is old. Kirchhoff's laws for circuits \cite{Kirchhoff1847} and Maxwell's analysis of frames \cite{Maxwell1864} rest on the same balance at every joint, of currents in a circuit and of forces in a frame, and Kron \cite{Kron1944} and Fenves and Branin \cite{FenvesBranin1963} later cast structural analysis as network topology. A network is described by its graph Laplacian, a matrix that records which nodes are connected and how strongly, and the stiffness matrix of a truss with pinned joints, whose members only stretch, is such a Laplacian with the direction of each member added \cite{Strang1986}. More recently, Ortiz-Tav\'arez, Stephenson and Mao gave one formulation for the linear response of mechanical, electrical, thermal and diffusive networks in any number of dimensions \cite{OrtizTavarez2025}. This shared formulation allows a loaded lattice to be read as a flow network (Fig.~\ref{fig:network}). Current and force obey the same balance at every joint, and both tend to divide among parallel paths in proportion to how easily each path carries them, which is the conductance of the path for current and the axial stiffness of the path for force. Therefore, when the conductance of each member is set to its axial stiffness, current fed in where the loads act and drawn off at the supports follows paths that resemble the load paths. Similarly, a damage that cuts a load path also cuts a current path and raises the electrical resistance of the lattice. Finally, the forces in the members follow from a simplified mechanical model on the same graph, which is much smaller than an FEM model.

This paper presents a process that builds on this shared formulation to take graph science to structural design (Fig.~\ref{fig:network}D). In this process, graph tools rank load paths and load cases, flag the damaged states that may cause failure, and propose member areas and lattice layouts, while a frame FEM verifies every final design. The process combines established methods for currents and resistance in networks \cite{Brandes2005,KleinRandic1993,Hager1989}, for buckling estimates \cite{Bathe2014} and for structural optimization with and without damage \cite{Haftka1992,Stolpe2019,Fairclough2023} with graph tools developed in this work. The main new tool is the graph estimate of a damaged state, which predicts whether the lattice after a damage stays within its limits from one FEM analysis of the lattice before the damage. The graph estimate relies on a simplified mechanical model on the graph, the graph-theoretic (GT) surrogate FEM, which is a truss model written in graph form. The surrogate starts from the formulation of ref.~\citenum{OrtizTavarez2025} and adds what a design needs, namely the member areas, member buckling, damage and many load cases. The other new tools set member areas and lattice layouts from the current. The process is evaluated on a sample wingbox, the load-carrying structure of an aircraft wing, using two ordered lattices and one disordered lattice, under 183 load cases representative of a light aircraft and with a damage requirement. The aircraft wingbox is a particularly interesting example for structural design since it carries loads from multiple directions that cause axial and shear forces and bending and torsional moments in the structure. It is also typically sized for minimum mass while staying within its strength, stiffness and stability limits. Four design studies are presented, covering design for many load cases, design for the loss of any joint, lattice generation and the screening of candidate lattices. In three of the studies the graph tools complete the design and the FEM only verifies it. In the design for the loss of any joint the FEM also corrects the physics that the graph models lack, which is referred to here as a multi-fidelity design. \SIlink{Fig.}{fig:studies} follows each study from the initial lattice layout to the final design verified by the FEM.

\section*{Results}

\subsection*{Lattices as Flow Networks}
Three models of the same lattice are used in this work (Fig.~\ref{fig:network}C), and in all three models the joints of the lattice are the nodes of a graph while the members of the lattice are the edges (Fig.~\ref{fig:network}B). The first model is the electrical network, which has one degree of freedom per joint (the voltage of the joint) and members that act as resistors whose conductance grows with their area and falls with their length. Current is fed in at each loaded joint in proportion to the vertical load on that joint and is drawn off at the clamped root. The second model is the GT surrogate FEM, a simplified stand-in for the FEM. The GT surrogate FEM is a truss model, so its joints are pins with three degrees of freedom (the three displacements of the joint) and each member carries only an axial force, with no bending or twisting. Such a truss model suits lattices that carry their loads mostly by stretching their members \cite{DeshpandeAshbyFleck2001}. The third model is the frame FEM, which is the complete model and the reference of every comparison. In the frame FEM the joints are rigid, the members are beams that stretch, bend and twist, and the stress is the von Mises stress, which includes the stress from bending and twisting. In what follows, the FEM always refers to this frame FEM.

A wingbox, the load-carrying structure inside a wing, serves as the example on which the process is evaluated. The wingbox is swept and tapered, and it carries the loads of one wing of a 100\,kg aircraft. Its upper and lower skins are lattices, interior members link the joints of the two skins, and its root is clamped (Fig.~\ref{fig:network}A). The wingbox is designed for 183 load cases, which form a representative load set for a wing of this kind. These load cases combine 61 flight conditions from the design load rules for light aircraft \cite{FAR23} (on the maneuver and gust envelopes, in rolling and in level flight) with three distributions of the lift along the span. In order to compare ordered and disordered layouts, three versions of the wingbox are designed, each built from one lattice, and these three lattices are called the baseline lattices. The baseline lattices are a square lattice with straight load paths, a graded hexagonal lattice whose cells grow from root to tip, and a disordered Voronoi lattice, which has the most members (\SIlink{Fig.}{fig:lattice} and Table~\SIref{tab:lattices}).

A design is a lattice with a cross-sectional area chosen for every member, and a design passes when four quantities stay within their limits under every load case. These four quantities are the stress in each member, the buckling of each member on its own, the buckling of the lattice as a whole (called frame buckling) and the deflection of the wing tip (Materials and Methods). For each baseline lattice, the cross-sectional areas of the members are optimized with the FEM for the lowest mass that passes, and the resulting design is called the reference design of that lattice. The FEM is our own beam solver, which follows the solution steps of MSC Nastran \cite{MSCNastran2020Numerical}, a commercial FEM solver that is widely used in the aerospace industry, and reproduces the natural frequencies that MSC Nastran computes (\SIlink{Table}{tab:modes} and Fig.~\SIref{fig:modes}). Every speedup reported below is the time of a task with this FEM divided by the time of the same task with the graph tools. Where the FEM only verifies a finished design, the speedup of the graph steps and the time of the verification are given separately, and where the FEM is part of the design process, the time of its FEM analyses is included.

\subsection*{Load Paths, Damage and Response from the Graph}
\begin{figure*}[t!]
\centering
\includegraphics{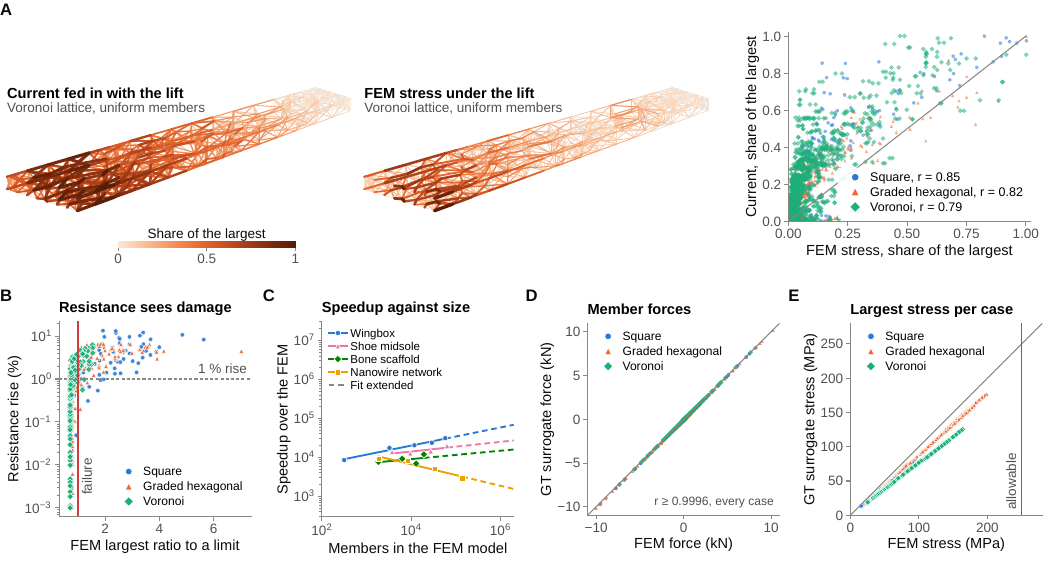}
\caption{What the graph tools give and what they leave to the FEM. (\emph{A}) One solve of the electrical network shows where the load travels, before any FEM analysis. In the plot each point is one member, with the current through the member against the FEM stress in the member. (\emph{B}) The resistance rises when a damage cuts load paths. Each point is one joint hit. The horizontal axis is the FEM result for that joint hit, the largest ratio of its stress, frame buckling or tip deflection to the limit, so a joint hit to the right of the vertical line causes failure. The resistance also rises for some joint hits that do not cause failure. (\emph{C}) Speedup of the resistance over one FEM statics solution per removed member, under one load case, when every member is removed in turn. The speedup tends to grow with the size of the three-dimensional lattices and falls as the planar nanowire network grows. Dashed lines extend the fits to larger lattices. (\emph{D}) The GT surrogate FEM tracks the member forces of the FEM almost exactly. (\emph{E}) The stress of the surrogate is the axial stress alone and leaves out bending, so the surrogate ranks the load cases, and the stress of every design comes from an FEM analysis. Each point is the largest stress in one load case.}
\label{fig:graph}
\end{figure*}

One solve of the electrical network shows where the load travels in a lattice before any FEM analysis is made (Fig.~\ref{fig:graph}A). On the three baseline lattices with uniform members, the current through a member is high where the FEM stress in that member is high, and this holds under every load case (Table~\ref{tab:tasks}). Since the electrical network has one degree of freedom per joint (Fig.~\ref{fig:network}C), one solve of the electrical network takes about a tenth of the time that the FEM needs for the same load case. In graph terms, the current through a member is the current-flow betweenness (CFB) of that member \cite{Brandes2005}, with the loaded joints as the sources and the root as the sink. A simpler graph measure, the edge betweenness centrality (EBC) \cite{Freeman1977} over the shortest paths from the loaded joints to the root (called here the count of shortest paths), was also considered. The count of shortest paths follows the FEM stress better on the square lattice, whose loads run along straight rows of members, but worse on the graded hexagonal and Voronoi lattices, where the load spreads over many paths (\SIlink{Table}{tab:paths}). The current is therefore used in the rest of this work, since it follows the FEM stress on all three lattices.

The electrical resistance of the lattice detects damage that cuts load paths at a very low cost (Fig.~\ref{fig:graph}B). Compared with one FEM statics solution per removed member under one load case, the resistance is about 8,500 times faster on the wingbox at its baseline size. In order to see how this speedup changes with the kind and the size of a lattice, the speedup was measured on four kinds of lattice built at several sizes, namely the wingbox and three lattices from other fields (the shoe midsole, the bone scaffold and the nanowire network of Fig.~\ref{fig:network}A). The speedup tends to grow with the size of the three-dimensional lattices and falls as the planar nanowire network grows, and the resistance stays thousands of times faster than the FEM on every lattice (Fig.~\ref{fig:graph}C and \SIlink{Section}{sec:graph}).

While the resistance measures the loss of load paths, the design of the wingbox also needs the stress and the buckling of the damaged lattice, which the resistance does not give. The fracture of a single member raises the resistance only when that member carries current. As a result, the loss of a bracing member that carries little current leaves the resistance almost unchanged, even when the lattice then buckles, and some damage that does not cause failure raises the resistance as well. For this reason, the design studies below use a more informative estimate, the graph estimate of the next section. The resistance could still be used directly in applications where the resistance of the lattice is itself of interest. In printed conductive lattices, for example, the measured electrical resistance tracks the initiation and the progression of damage \cite{Schneider2025}.

The GT surrogate FEM tracks the member forces of the FEM almost exactly (Fig.~\ref{fig:graph}D). The surrogate reproduces the axial force in every member and the tip deflection of the FEM while being 31 to 45 times faster than the FEM. The stresses of the surrogate, however, are lower than the stresses of the FEM (Fig.~\ref{fig:graph}E). This is because the surrogate is a truss model that gives only the axial stress in each member, whereas the von Mises stress of the FEM also includes the stress from bending. The difference in stress is therefore largest on the Voronoi lattice, whose members bend the most. Based on these observations, the surrogate is used for the member forces and to rank the load cases, since the load cases with the highest surrogate stress are also the load cases with the highest FEM stress, while the stress that verifies a design always comes from an FEM analysis. As part of the graph tools developed in this work, the GT surrogate FEM was also extended to solve for natural frequencies and mode shapes (\SIlink{Table}{tab:modes} and Fig.~\SIref{fig:modes}).

\subsection*{Every Damage under Every Load Case}
\begin{figure*}[t!]
\centering
\includegraphics{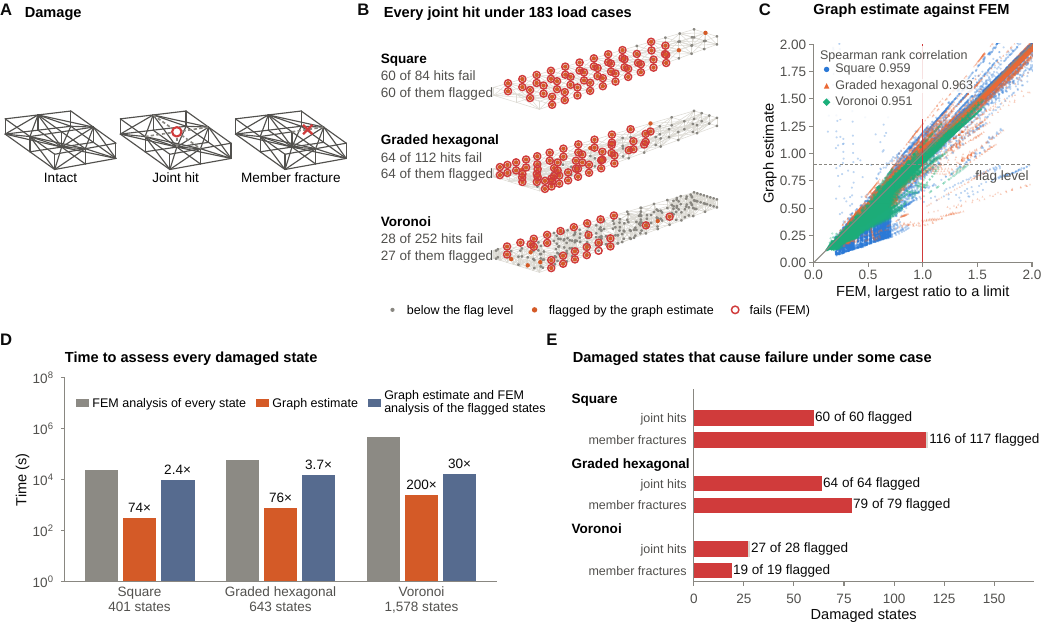}
\caption{Every damage under every load case becomes a graph problem. (\emph{A}) Two kinds of damage are considered, a joint hit and a member fracture. (\emph{B}) Which joint hits cause failure depends on the lattice. Many joint hits cause failure on the ordered lattices and few on the Voronoi lattice, so every damaged state of a design has to be examined. (\emph{C}) Each point is one damaged state under one load case, with the graph estimate on the vertical axis and the FEM result on the horizontal axis. Both axes give the largest ratio of stress, frame buckling or tip deflection to its limit, so a value above one means failure, and the graph estimate flags a damaged state above 0.9. The graph estimate and the FEM rank the points alike, so the graph estimate can flag with a small margin and miss few failures. (\emph{D}) Time to examine every damaged state. The graph estimate of every damaged state and the FEM analyses of the flagged states together take a fraction of the time of an FEM analysis of every damaged state. (\emph{E}) The flags of the graph estimate include 365 of the 367 damaged states that cause failure.}
\label{fig:damage}
\end{figure*}

Two kinds of damage are considered, each applied one at a time (Fig.~\ref{fig:damage}A). A joint hit removes every joint within 20\,mm of the joint that is hit, together with every member attached to a removed joint, and it represents the local loss that a projectile would cause. A member fracture removes a single member, which is the single-member failure of fail-safe design \cite{Stolpe2019}. The lattice after one such damage is called a damaged state, and a damaged state causes structural failure when its stress, its frame buckling or its tip deflection exceeds its limit under any of the 183 load cases. The FEM treats each damaged state as a new structure and analyzes it under every load case, as is done in fail-safe optimization \cite{Stolpe2019,Jansen2014,ZhouFleury2016}. The graph estimate is a cheaper prediction of whether a damaged state causes failure, and it achieves this by reusing what is known about the design before the damage, called the intact design. The graph estimate takes three steps. First, the GT surrogate FEM is solved on the damaged lattice. Second, the surrogate stresses are corrected for the bending that the surrogate leaves out, using one FEM analysis of the intact design. Third, the frame buckling of the damaged lattice is estimated from the buckling shapes of the intact design, while the joints next to the damage are allowed to move freely. The result indicates how close the damaged state comes to each of its limits on stress, frame buckling and tip deflection, and a damaged state is flagged for an FEM analysis when the graph estimate puts it within 10\,\% of a limit (Materials and Methods).

Which damage matters depends on the lattice and on the load case, so a design has to be examined for every damaged state under every load case, and the graph estimate makes this examination affordable (Fig.~\ref{fig:damage}B to E). On the three reference designs, the flags of the graph estimate include 365 of the 367 damaged states that cause failure, and the graph estimate ranks the pairs of damaged state and load case much as the FEM does (rank correlation 0.95 to 0.96). Since the graph estimate reuses one FEM analysis of the intact design for all damaged states, the graph estimate of every damaged state is about 75 to 200 times faster than the FEM analysis of every damaged state (Fig.~\ref{fig:damage}D). The flagged states still need an FEM analysis, however, so the speedup of the whole task (the graph estimate of every damaged state followed by the FEM analysis of the flagged states) depends on how many states are flagged. This speedup is about 2 times on the square lattice, where about half of the damaged states are flagged, and 30 times on the Voronoi lattice, where few damaged states are flagged (Table~\ref{tab:tasks}).

\subsection*{Design for Many Loads and for the Loss of Any Joint}
The first study designs a lattice for many load cases by repeating the optimization that gave the reference design, now with the GT surrogate FEM in place of the FEM in every step. Each step of the optimization enlarges the members whose stress or member buckling is above its target and thins the other members, which is the classical method of fully stressed design \cite{Haftka1992} extended to member buckling \cite{Khot1977} (Materials and Methods). Since this update of the member areas needs only the member forces, which the surrogate tracks almost exactly, the surrogate can take the place of the FEM. The graph steps alone produce the design 25,000 to 30,000 times faster than the FEM optimization, and one FEM analysis then verifies the design. On all three lattices this first FEM analysis confirmed the design with no change. This is because the area update aims at a stress below the allowed stress, which leaves room for the bending stress that the surrogate lacks, while frame buckling and the tip deflection stayed well within their limits on these designs. The design also matches the mass of the design from the FEM optimization within 0.4\,\% (Fig.~\ref{fig:design}A). An interesting observation is that the FEM analysis that verifies the design takes more than 99.9\,\% of the total time. Even with this FEM analysis included, the design is still about eight times faster than the FEM optimization, which needs one FEM analysis in every step and eight or nine FEM analyses in all (\SIlink{Table}{tab:nocheck}). In other words, with the graph tools the design is reached with one FEM analysis in place of eight or nine, at nearly the same mass.

The second study designs a lattice for the loss of any joint, so that the stress, buckling and deflection of the design stay within their limits after any one joint hit under all 183 load cases \cite{Stolpe2019,Jansen2014,ZhouFleury2016}. With the FEM only, this design repeats two steps. First, an FEM analysis of every joint hit identifies the joint hits that cause failure, which are added to a list called the working set \cite{Stolpe2019}. Next, the member areas are optimized with the FEM so that the intact lattice and the lattice after every joint hit in the working set stay within their limits. The two steps are repeated until no joint hit causes failure, and since each repetition requires an FEM analysis of every joint hit, the FEM-only design is costly.

With the graph tools, the same design becomes a multi-fidelity design, where the graph models do most of the work and the FEM corrects the physics that the graph models lack. Starting from the intact design for many load cases, the graph estimate takes the place of the FEM analysis of every joint hit when building the working set. The member areas are then updated for the intact lattice and the joint hits in the working set. The working set built with the graph estimate holds nearly the same joint hits as the working set of the FEM-only design. The FEM is needed in two places. Each graph estimate of every joint hit relies on one FEM analysis of the intact design, since this analysis provides the bending stress and the buckling shapes that the GT surrogate FEM lacks. Once the design has settled, the FEM analyzes the joint hits flagged by the graph estimate, and the overstressed members of any analyzed joint hit that fails are enlarged. A joint hit can also leave the damaged lattice able to move without stretching any member. Such a lattice is called a mechanism, and the GT surrogate FEM cannot analyze it. The graph tools identify the joint hits that leave a mechanism from the graph alone, and the FEM analyzes these joint hits together with the flagged joint hits. As a result, the multi-fidelity designs need 1 to 13\,\% of the FEM analyses of the FEM-only designs and are 7.0 to 59 times faster with all of their FEM analyses included (Fig.~\ref{fig:design}B and \SIlink{Table}{tab:failsafe}), while being 0.5 to 2.2\,\% lighter. The square lattice is at the lower end of this range, since about half of its joint hits leave a mechanism and go to the FEM, and its multi-fidelity design is still close to an order of magnitude faster than its FEM-only design. 
To confirm that the flags can be relied on, every joint hit of the three multi-fidelity designs was also analyzed with the FEM, and no joint hit exceeded a limit. This test is not part of the process or of its time.

An interesting observation from this study is how differently the three lattices pay for damage tolerance. The square and graded hexagonal lattices need 66 to 72\,\% more mass than their designs with no damage requirement to tolerate the loss of any joint, whereas the disordered Voronoi lattice needs about 20\,\% more (Fig.~\ref{fig:design}B). This is because the many load paths of the Voronoi lattice carry the load around a lost joint, which suggests that disorder may be a practical route to damage-tolerant design.

\subsection*{Generating and Screening Ordered and Disordered Lattices}
\begin{figure*}[t!]
\centering
\includegraphics{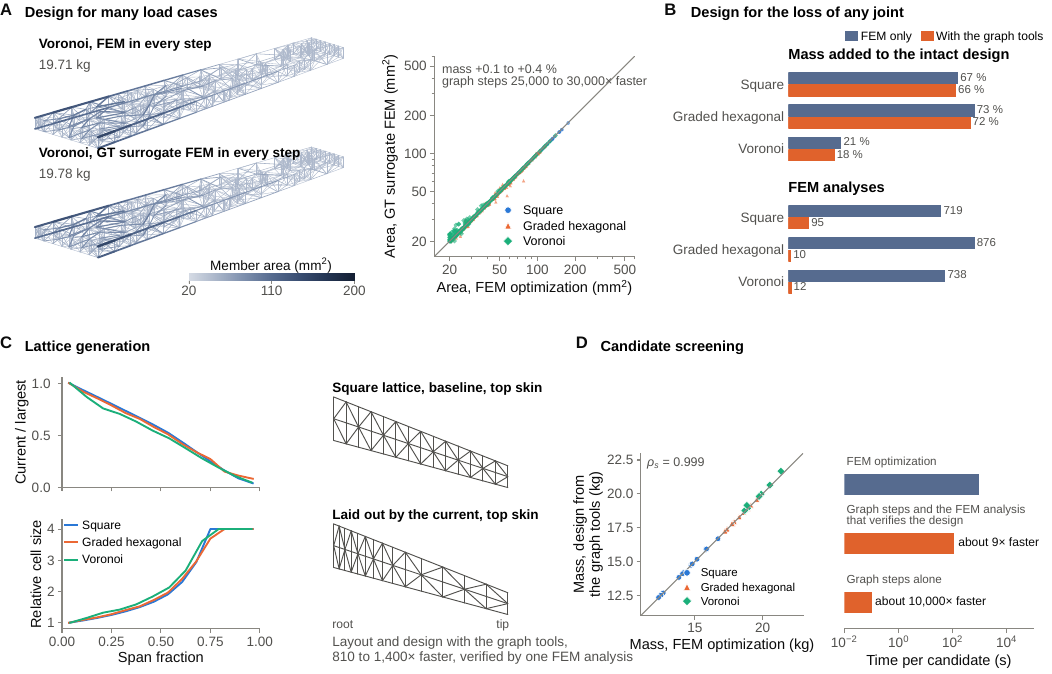}
\caption{The graph tools propose designs and the FEM verifies them. (\emph{A}) Design for many load cases. The optimization with the GT surrogate FEM gives a design within 0.4\,\% of the mass of the optimization with the FEM in every step. The graph steps are 25,000 to 30,000 times faster than the FEM optimization, and one FEM analysis verifies the design. In the plot each point is one member, with its area from the optimization with the GT surrogate FEM against its area from the FEM optimization. (\emph{B}) Design for the loss of any joint, a multi-fidelity design. The graph tools build the working set of joint hits that the design must be strengthened against, and the FEM corrects the physics that the graph models lack and analyzes the flagged joint hits. The multi-fidelity design needs 1 to 13\,\% of the FEM analyses of the FEM-only design. To tolerate the loss of any joint, the Voronoi lattice needs about 20\,\% more mass and the ordered lattices need 66 to 72\,\% more. (\emph{C}) Lattice generation. The current gives a load profile along the span (top left), and the load profile sets the cell size (bottom left). The resulting layout is a lattice in which every joint stays connected to the root after the loss of any two members (right). The layout and the design with the graph tools are 810 to 1,400 times faster than the FEM optimization of the baseline lattice, and one FEM analysis verifies the design. (\emph{D}) Candidate screening. Left, each point is one candidate, with the mass of its design from the graph tools against the mass of its FEM optimization, both for the intact lattice. The two masses rank the candidates alike (rank correlation $\rho_s = 0.999$). Right, the time to screen one candidate, as a mean over the 31 candidates. The graph steps alone are about 10,000 times faster than the FEM optimization, and about 9 times faster with the FEM analysis that verifies the design.}
\label{fig:design}
\end{figure*}

The third study generates a new lattice and asks whether the current alone, with no FEM analysis, can decide where the cells of a lattice should go (Fig.~\ref{fig:design}C). The idea is to place material where the load is. The current through the baseline lattice, collected along the span over all load cases, gives a profile of the load along the span that is high near the root and low near the tip. The cells of the new lattice are then made small where this load profile is high and up to four times larger where the load profile is low. In addition, every joint of the new lattice keeps at least three paths to the root that share no member, so that every joint stays connected to the root after the loss of any two members. Once the layout is set, the graph tools design the generated lattice, with the GT surrogate FEM optimizing the member areas starting from the one-shot design. 

A cheaper alternative to the optimization is the one-shot design, which sets all member areas in a single step, each area in proportion to the current through that member, with no optimization. One scale sets all the areas at once and is fitted so that the member with the largest stress meets the stress target, so most other members end up thicker than their own stress requires, and the one-shot design is heavier than the optimized design. The one-shot design serves two purposes in the studies that follow. It is the starting point of the lattice generation, where the optimization then removes the extra material, and it sets the member areas of the feasible candidates from the screening study, where further optimization with the GT surrogate FEM brings the mass to within 1.6\,\% of the FEM optimization in a fraction of a second.

The layout and the design of the generated lattice with the graph tools are 810 to 1,400 times faster than the FEM optimization of the baseline lattice, and one FEM analysis then verifies the design. On all three lattices this first FEM analysis confirmed the design with no change, and the design is within 0.5\,\% of the mass of the FEM optimization of the same generated lattice. As in the first study, the FEM analysis that verifies the design takes almost all of the total time (about 99\,\%).

The fourth study screens candidate lattices, where the graph tools give every candidate a design in a fraction of a second and the mass of this design ranks the candidates (Fig.~\ref{fig:design}D). The candidates are 34 lattices of the three families that differ in the number, the size and the grading of their cells. They are drawn by a Latin hypercube sample \cite{McKay1979}, which spreads the candidates evenly over the possible numbers, sizes and gradings of cells. A graph test first sets aside three candidates that are mechanisms, which the GT surrogate FEM cannot analyze. Each of the other 31 candidates then gets a one-shot design for the 183 load cases, further optimized with the GT surrogate FEM, which one FEM analysis verifies, and all 31 designs stayed within their limits. For comparison, every candidate was also optimized with the FEM. The mass of this design ranks the candidates much as the mass of the FEM optimization does (rank correlation 0.999), while the graph steps alone are about 10,000 times faster than the FEM optimization of a candidate. With the FEM analysis that verifies the design, the screening is about 9 times faster than the FEM optimization of every candidate, since this FEM analysis again takes almost all of the time of the screening with the graph tools. It should also be noted that the advantage of the graph tools grows as the screening asks for more. When the screening also analyzes every joint hit of every candidate, as a damage tolerance requirement would ask, the screening with the graph tools is about 115 times faster than the screening with the FEM (\SIlink{Fig.}{fig:screening}).

\begin{table*}[t!]
\centering
\caption{The tasks that the graph tools take over from the FEM, with the speedup and the agreement of each. Each row is one task. The columns give the FEM work that the graph tool replaces, the speedup (the time of the task with the FEM divided by its time with the graph tools), how closely the result of the graph tool agrees with the FEM, and the main limitation of the graph tool. The values are ranges over the three baseline lattices. In three of the studies the graph steps alone reach a feasible design, and the first speedup is that of the graph steps. The second speedup adds the one FEM analysis that verifies the design, which takes about 99\,\% of the total time. In the multi-fidelity design the FEM is part of the process, and the speedup includes all of its FEM analyses.}
\label{tab:tasks}
\begin{tabular}{>{\raggedright\arraybackslash}p{3.1cm}>{\raggedright\arraybackslash}p{2.7cm}%
>{\raggedright\arraybackslash}p{3.2cm}>{\raggedright\arraybackslash}p{4.3cm}>{\raggedright\arraybackslash}p{2.3cm}}
Task & Replaces & Speedup & Agreement with the FEM & Limitations \\
\midrule
Load paths from the current & FEM statics, one load case & 59 to 150$\times$ & $r = 0.78$ to $0.85$ with the FEM member stress, the median over the 183 load cases (Fig.~\ref{fig:graph}A shows one load case) & No stress values \\
GT surrogate FEM forces, 183 load cases & FEM statics & 31 to 45$\times$ & Forces $r \geq 0.9996$, tip within 1.5\,\% & No member bending \\
Every joint hit and member fracture, 183 load cases & FEM analysis of every damaged state & 2.4 to 30$\times$ & Finds 365 of 367 failing damaged states, rank correlation 0.95 to 0.96 over the pairs of damaged state and load case & Flags need FEM confirmation \\
\midrule
Design for many load cases & FEM optimization, with the FEM in every step & 25,000 to 30,000$\times$ to a feasible design with the graph steps alone. 7.6 to 8.2$\times$ with the one FEM analysis that verifies it & Mass $+0.1$ to $+0.4$\,\%, design confirmed by the first FEM analysis & The FEM verifies the finished design \\
Design for the loss of any joint, a multi-fidelity design & FEM-only design for the loss of any joint & 7.0 to 59$\times$ & Mass $-2.2$ to $-0.5$\,\% against the FEM-only design, no failing joint hit in the FEM analysis of every joint hit & Can miss a joint hit that buckles in a new shape \\
Lattice generation & FEM optimization of the baseline lattice & 810 to 1,400$\times$ to a feasible design with the graph steps alone. 4.7 to 13$\times$ with the one FEM analysis that verifies it & Design confirmed by the first FEM analysis and within 0.5\,\% of the mass of the FEM optimization of the same lattice, every joint stays connected to the root after the loss of any two members & The process is new, so the FEM is needed to build trust, and this verification takes about 99\,\% of the time \\
Candidate screening & FEM optimization of every candidate & About 10,000$\times$ to a feasible design of each candidate with the graph steps alone. About 9$\times$ with the FEM analysis that verifies each design & Rank correlation 0.999 between the mass of the design from the graph tools and the mass of the FEM optimization, the design of all 31 candidates confirmed by its FEM analysis & Cannot screen lattices with mechanisms \\
\bottomrule
\end{tabular}
\addtabletext{$r$, Pearson correlation. Rank correlation, Spearman.}
\end{table*}

\section*{Discussion}
The speed of the graph tools comes from one formulation that four kinds of network share, the graph Laplacian. The current ranks the members by the load they carry and the resistance shows which damage cuts load paths, while only the GT surrogate FEM, which gives the member forces, is a mechanical model. Solves on the graph are cheap for two reasons. First, the graph models have one or three degrees of freedom per joint and a small fraction of the nonzero matrix entries of the frame FEM. Second, the loss of a member changes the Laplacian by one term, so the effect of that loss follows from the solution of the intact lattice with no new model (Eq.~\ref{eq:dR}) \cite{Hager1989}. The speedups that include the FEM are largest where the FEM must analyze many structures, as for the damaged states of a design, since the frame buckling of every load case, which the FEM computes anew for every structure, makes up most of the FEM time for this task. The four studies also show that the FEM can be used in two ways. In the design for many load cases, in the lattice generation and in the candidate screening, the FEM verifies a design that the graph tools have already completed, and this verification takes almost all of the time. In the design for the loss of any joint, the FEM also corrects the physics that the graph models lack, which makes it a multi-fidelity design.

Fast design makes patterns across lattices visible. A key takeaway from this example is that the family of a lattice mattered more for its damage tolerance than the sizes and grading of its cells. Across the 31 candidate lattices of the fourth study, a joint hit caused failure less often on every Voronoi candidate than on any square or graded hexagonal candidate (\SIlink{Fig.}{fig:screening}). Similarly, the Voronoi baseline lattice needed about 20\,\% more mass to tolerate the loss of any joint, while the ordered baseline lattices needed 66 to 72\,\% more (Fig.~\ref{fig:design}B). Although the Voronoi lattice required the smallest relative increase in mass to tolerate the loss of any joint, the square lattice achieved the lowest absolute mass of the three resulting designs. The relative cost of damage tolerance and the minimum structural mass are distinct design considerations. An open question is whether the Voronoi lattice is more damage tolerant because it is disordered or because it is more highly connected. While patterns of this kind were found for this wingbox, these loads and this damage model, the graph tools make such patterns cheap to look for in other structures.

The graph tools have limits, and some damaged states need additional scrutiny. In a design for the loss of any joint, a joint hit that causes failure would go unnoticed if its graph estimate stayed below the flag threshold and it left no mechanism. For this reason, the graph estimate is built to err toward flagging, and a joint hit that leaves the damaged lattice with a mechanism is analyzed with the FEM together with the flagged joint hits (Materials and Methods). A joint hit that buckles in a shape unlike the buckling shapes of the intact design can still stay below the flag threshold, which is why every joint hit of the three designs was also analyzed with the FEM.

Since the process is modular, each module could be replaced while the graph tools stay the same. For example, a bone scaffold would bring loads from daily activity, a stiffness target, a limit on porosity and strut fracture as its damage, while a shoe midsole would bring foot pressures and a target compliance. Similarly, a conductive nanowire coating \cite{Wu2025} carries current by design, and its damage would be the break of a wire.

Several next steps would extend this work. Rotational degrees of freedom in the surrogate would let the surrogate carry the bending of the members at weakly braced joints, grading across the chord and aeroelastic loads would extend the wing example, and experiments on printed lattices would test the agreement with real structures.
Once the graph tools are tested on more structures, intermediate design decisions could rest on the graph tools alone, at the speed of the graph steps reported above (\SIlink{Table}{tab:nocheck}).

\matmethods{
\subsection*{Sample Wingbox and Loads}
The wingbox has a half-span of 4\,m, a root chord of 1\,m, a taper ratio of 0.5, a sweep of 20$^\circ$ and a depth of 0.16\,m, with members of solid circular aluminum rods ($E = 70$\,GPa, Poisson's ratio $\nu = 0.33$ and density $\rho = 2{,}700$\,kg/m$^3$). The construction of the three baseline lattices is given in \SIlink{Table}{tab:lattices}, with drawings of the three lattices in Fig.~\SIref{fig:lattice}. The 183 design load cases combine 61 conditions of 14 CFR Part 23 \cite{FAR23}, 20 on the maneuver envelope with load factors from $-2$ to 5, 20 gusts between the cruise and dive speeds \cite{Pratt1954}, 20 rolling conditions with the aileron up or down at two thirds of the maneuver load factor, and level flight, with elliptic, Schrenk \cite{Schrenk1940} and vortex-lattice \cite{KatzPlotkin2001} lift distributions along the span and the thin-airfoil loading along the chord (\SIlink{Fig.}{fig:loads} and Tables~\SIref{tab:aircraft} and \SIref{tab:conditions}). The maneuver lift of Figs.~\ref{fig:network} and \ref{fig:graph} is the case at the design maneuvering speed with a load factor of 5 and the elliptic distribution. Each load acts on the joints of the skins, half on each skin, each joint carrying the load of the planform nearest to it, so every lattice and model receives the same nodal forces.

\subsection*{Design Problem}
The member areas $A_e$ of a given lattice minimize its mass under the limits of every load case,
\begin{align}
&\min_{\mathbf{A}}\ \textstyle\sum_e \rho A_e L_e \quad\text{subject to}\nonumber\\
&\sigma_e \le \sigma_\mathrm{allow},\quad u_{b,e} \le 1,\nonumber\\
&u_{b,\mathrm{frame}} \le u_{b,\mathrm{allow}},\quad |u_\mathrm{tip}| \le u_{\max},\nonumber\\
&A_{\min} \le A_e \le A_{\max},\quad \frac{\max_{\mathcal{N}_i} A}{\min_{\mathcal{N}_i} A} \le r_{\max},
\label{eq:problem}
\end{align}
where $L_e$ is the member length, $\sigma_e$ the largest member stress, $u_{b,e}$ the compressive force divided by the Euler buckling load with pinned ends, $u_{b,\mathrm{frame}}$ the inverse of the lowest load factor of frame buckling, $u_\mathrm{tip}$ the tip deflection, $\mathcal{N}_i$ the members at joint $i$ and $r_{\max}$ the largest ratio of the areas at a joint, with the values of this study given under Settings of This Study. For the intact structure, individual member buckling limits are imposed in addition to the frame buckling constraint. For damaged states, structural integrity is assessed through the maximum member stress, the elastic buckling load of the damaged frame, and the tip deflection. The individual pin-ended Euler buckling criterion is retained as a sizing measure but is not imposed as an independent failure criterion following damage. This distinction accounts for the rotational restraint provided by the surrounding lattice and the redistribution of loads following damage.

\subsection*{Frame FEM}
Each member is divided into four Euler--Bernoulli beam elements, with six degrees of freedom at every joint and at the three points inside the member. The member stress is the von Mises stress at the outer surface of the member, and frame buckling is the linear buckling problem with the consistent geometric stiffness \cite{Przemieniecki1968}. A mesh convergence study showed that four elements per member are enough (\SIlink{Table}{tab:mesh}), since the points inside a member let the member buckle between its joints, which the frame buckling of the lattice depends on. As MSC Nastran does \cite{MSCNastran2020Numerical}, the solver makes one symmetric sparse factorization per structure and shares it among the load cases, as the subcases of a static solution do. The solver builds a new model for every damaged structure, and for frame buckling it runs one buckling analysis per load case and structure. The natural frequencies of the solver on the three reference designs differ from those of MSC Nastran by less than 0.003 percent (\SIlink{Table}{tab:modes}).

\subsection*{Graph Laplacian, Current and Resistance}
With the incidence matrix $\mathbf{B}$, which holds $+1$ and $-1$ at the two joints of each member, and member weights $k_e$, the weighted Laplacian is
\begin{equation}
\mathbf{L} = \mathbf{B}^\mathsf{T} \operatorname{diag}(k_e)\, \mathbf{B}.
\label{eq:lap}
\end{equation}
Currents $\mathbf{f}$ fed in at the loaded joints, with the root joints grounded, give the joint potentials and the member currents,
\begin{equation}
\mathbf{L}_{ff}\,\mathbf{v}_f = \mathbf{f}_f, \qquad i_e = k_e\,(v_i - v_j), \quad e = (i, j),
\label{eq:current}
\end{equation}
where $f$ marks the free joints. With $k_e = EA_e/L_e$ and $\mathbf{f}$ the vertical loads, $|i_e|$ is the current through member $e$ with the loads as sources and the root as sink, the flow that current-based centralities of networks are built on \cite{Brandes2005}. The resistance uses the conductances $g_e = A_e/(\rho_\mathrm{el}L_e)$ and currents $I_i$ in proportion to the vertical loads,
\begin{equation}
R = P/I^2, \qquad P = \textstyle\sum_i I_i v_i, \qquad I = \textstyle\sum_i I_i,
\label{eq:R}
\end{equation}
the dissipated power over the square of the total current. A joint where current is fed in is called an electrode. After a joint hit, the current of each electrode at a removed joint moves to the surviving joints that were connected to the removed joint, in the same way as the load on a removed joint (Damaged States and Their Graph Estimate). The resistance of the damaged lattice ($R$) is compared with the resistance of the intact lattice fed with the same currents at the same joints. The loss of member $e$ changes the power by the Sherman--Morrison formula \cite{Hager1989},
\begin{equation}
\Delta P = \frac{i_e^2/g_e}{1 - g_e R_e}, \qquad \frac{\Delta R}{R} = \frac{\Delta P}{P},
\label{eq:dR}
\end{equation}
where $R_e$ is the effective resistance between the ends of the member \cite{KleinRandic1993}. A joint hit removes several members, so the resistance after a joint hit is computed by solving the damaged network. The shortest-path count (\SIlink{Table}{tab:paths}) uses the length of each member divided by its area ($L_e/A_e$) as the length of that member on a path \cite{Freeman1977}.

\subsection*{GT Surrogate FEM}
The surrogate treats the lattice as a pin-jointed graph with three displacements $\mathbf{u}$ per joint. The compatibility matrix $\mathbf{C}$ holds the direction cosines of each member at its two joints, and
\begin{equation}
\mathbf{K} = \mathbf{C}^\mathsf{T} \operatorname{diag}\!\left(\frac{EA_e}{L_e}\right) \mathbf{C},
\qquad \mathbf{N} = \operatorname{diag}\!\left(\frac{EA_e}{L_e}\right) \mathbf{C}\,\mathbf{u}
\label{eq:surrogate}
\end{equation}
give the stiffness matrix, a Laplacian with $3\times3$ blocks, and the member forces. The formulation is that of ref.~\citenum{OrtizTavarez2025}, written for spring networks in $d$ dimensions and shown there on two-dimensional networks, and implemented by the same group in the ResponseGT software \cite{ResponseGT}. This work uses its own implementation, which applies the formulation to three-dimensional lattices and adds what a design needs (\SIlink{Section}{sec:fem} and Table~\SIref{tab:developments}). The surrogate needs a pin-jointed graph without mechanisms, that is, a lattice that cannot move without stretching a member \cite{Pellegrino1986}.

\subsection*{Damaged States and Their Graph Estimate}
A joint hit removes every joint within a set radius of the hit joint, together with every member attached to a removed joint. The part of the lattice that is still connected to the root is kept. Joints that are left with fewer than three members are removed as well, and this is repeated until none is left. The load on each removed joint is moved to the surviving joints that were connected to the removed joint, so that the total force and its moment stay the same (\SIlink{Eq.}{eq:transfer}). Every joint except the root joints is hit in turn, and every member is fractured in turn. A damaged state is judged by one number ($u$), the largest ratio of its stress, its frame buckling load fraction and its tip deflection to their limits, over its load cases $c$,
\begin{equation}
u = \max_c \max\!\left(\frac{\sigma_c}{\sigma_\mathrm{allow}},
\frac{u_{b,\mathrm{frame},c}}{u_{b,\mathrm{allow}}}, \frac{|u_{\mathrm{tip},c}|}{u_{\max}}\right),
\label{eq:u}
\end{equation}
and the damaged state causes failure when $u > 1$. The FEM analysis of a damaged state gives its statics and its frame buckling under every load case. The graph estimate solves the surrogate on the damaged lattice. The surrogate gives the axial stress of each member, while the stress from the FEM also includes the bending stress of the member. One FEM analysis of the intact design shows how much stress the surrogate leaves out of each member under each load case. The graph estimate uses this FEM analysis to correct the surrogate stress of each member in the damaged lattice ($\sigma_g^{(d)}$), member by member and load case by load case,
\begin{equation}
\hat\sigma = \max\!\left[\sigma_g^{(d)} + (\sigma_F - \sigma_g),\ r_\sigma\, \sigma_g^{(d)}\right],
\label{eq:corr}
\end{equation}
where $\sigma_F$ and $\sigma_g$ are the stresses of the same member in the intact design, from the FEM and from the surrogate. The first term in the brackets adds the stress that the surrogate left out of the member in the intact design. The second term scales the surrogate stress by the ratio of the two stresses of the intact design ($r_\sigma = \sigma_F/\sigma_g$), which is limited to the range from 1 to 5. The corrected stress ($\hat\sigma$) is the larger of the two terms, so the graph estimate errs toward flagging. The two terms are the additive and the multiplicative corrections of multi-fidelity optimization \cite{Chang1993,Eldred2004}. The tip deflection of the surrogate on the damaged lattice is scaled by the ratio of the FEM tip deflection to the surrogate tip deflection of the intact design. Frame buckling is estimated on a basis ($\boldsymbol{\Phi}$) made of the lowest buckling modes of the intact design under the load cases with the largest frame buckling load fraction (Settings of This Study), scaled so that $\boldsymbol{\Phi}^\mathsf{T}\mathbf{K}\boldsymbol{\Phi} = \mathbf{I}$. The basis is extended at the joints next to the damage. For a joint hit these are the joints that were connected to a removed joint. For a member fracture they are the two end joints of the fractured member and the joints connected to those two end joints. The extension adds the six degrees of freedom of each joint next to the damage and the bowing of the members attached to it \cite{CraigBampton1968}. The estimated frame buckling load fraction is
\begin{equation}
\hat u_{b,\mathrm{frame}} = \lambda_{\max}\!\left(-\sum_e N_e \mathbf{G}_e,\ \mathbf{I} -
\sum_{e\in\mathcal{R}} \mathbf{S}_e\right),
\label{eq:ritz}
\end{equation}
which is the largest eigenvalue of the eigenvalue problem that the two matrices in the parentheses define. The first matrix comes from the geometric stiffness of the damaged lattice under the surrogate member forces, and the second matrix is the stiffness of the damaged lattice. Here $\mathbf{G}_e$ is the geometric stiffness of member $e$ under a unit axial force and $\mathbf{S}_e$ is the stiffness of member $e$, each projected on the basis, $N_e$ is the surrogate force in member $e$ and $\mathcal{R}$ is the set of removed members \cite{Bathe2014}. A damaged state is flagged when its graph estimate exceeds the flag threshold, which is set below one, and an FEM analysis of the flagged state then confirms or clears the flag. A joint hit that leaves the damaged lattice with a mechanism is analyzed with the FEM together with the flagged joint hits (\SIlink{Section}{sec:damage}). The time of the graph estimate includes the FEM analysis of the intact design, with the frame buckling of every load case.

\subsection*{Optimization and One-Shot Design}
Each step of the optimization measures how close each member is to its limits by the utilization of the member, $u_e = \max(|\sigma_e|/\sigma_\mathrm{target}, u_{b,e}/u_{b,\mathrm{allow}})$, taken as the largest value over the load cases and the damaged states considered. The step then updates the area of the member \cite{Haftka1992,Khot1977},
\begin{align}
\tilde A_e &= A_e\, u_e^{1/(1+\eta)},\nonumber\\
A_e^\mathrm{new} &= \beta \tilde A_e + (1-\beta) A_e,
\label{eq:update}
\end{align}
where $\eta$ damps the update, $\beta$ is the share of the step that is taken, and the new area ($A_e^\mathrm{new}$) is kept between the smallest and the largest allowed area ($A_{\min}$ and $A_{\max}$). The optimization starts from uniform areas. After each update, the smaller members at each joint are thickened until the ratio of the largest to the smallest area at the joint is within its limit ($r_{\max}$). In an optimization with the FEM, a frame buckling load fraction above the allowed value raises the utilization ($u_e$) of every member. A design is accepted when its mass has settled and an FEM analysis confirms that the design stays within its stress, buckling and deflection limits under every load case. When the GT surrogate FEM optimizes the areas, this is the only FEM analysis. The one-shot design starts from the current through each member on the lattice with uniform areas. For each load case the member currents are divided by the largest member current of that load case, and each member keeps its largest value over the load cases ($d_e$, \SIlink{Eq.}{eq:demand}). The one-shot design then sets
\begin{equation}
A_e = \max\!\left(A_{\min} + s\, d_e,\ \sqrt{\frac{4 P_e L_e^2}{\pi E\, u_{b,\mathrm{allow}}}}\right),
\label{eq:oneshot}
\end{equation}
where the scale ($s$) is fitted in two surrogate analyses of every load case so that the largest surrogate stress meets the stress target. The second term keeps each compressed member, with its largest compressive force ($P_e$), within the allowed fraction of its Euler buckling load. The limit on the ratio of the areas at a joint is then applied as in the optimization.

\subsection*{Design for the Loss of Any Joint}
With the graph tools the design is a multi-fidelity design, and the area update (Eq.~\ref{eq:update}) covers the intact design and the joint hits in the working set (\SIlink{Fig.}{fig:studies}\emph{B}). For the intact design, the member stresses and member buckling fractions come from the FEM analysis of the intact design that is part of the graph estimate, while for the joint hits in the working set they are the corrected member stresses and the member buckling fractions of the graph estimate. Once the mass has settled, three steps repeat until no flagged joint hit fails. The FEM analyzes the flagged joint hits and the joint hits that leave a mechanism, the overstressed members of the joint hits that fail are enlarged, and the graph estimate of every joint hit is made again. Since a frame buckling mode after a joint hit can be local to the members around the damage, a frame buckling rule is used in the design for the loss of any joint to thicken the members that hold most of the strain energy of each frame buckling mode whose load fraction is above the allowed value. The rule does so by raising the utilization ($u_e$) of these members, which concentrates the added material where the buckling mode stores most of its strain energy.

\subsection*{Lattice Generation and Screening}
The current values ($d_e$) of the members in the spanwise interval $j$, of width $\Delta y_j$, set the number of cells per unit span in that interval ($n_j$),
\begin{equation}
\bar d_j = \frac{1}{\Delta y_j} \sum_e d_e\, \ell_{e,j}, \qquad
n_j \propto \max\!\left(\bar d_j, \bar d_{\max}/4\right),
\label{eq:layout}
\end{equation}
where $\bar d_j$ is the current profile in interval $j$, $\bar d_{\max}$ is its largest value over the intervals and $\ell_{e,j}$ is the length of member $e$ projected on the span within interval $j$. The square and graded hexagonal lattices apply this profile to the width of their spanwise cells, and the Voronoi lattice applies it to the density of its seed points. The number of paths from each joint to the root that share no member is counted by maximum flow \cite{FordFulkerson1956}. The candidates of the screening study are generated by sampling the generator parameters of each lattice family with a Latin hypercube \cite{McKay1979} (\SIlink{Table}{tab:screen}), and every candidate without a mechanism gets a one-shot design under the 183 load cases, further optimized with the GT surrogate FEM, which one FEM analysis then verifies. The FEM optimization of every candidate under the same load cases gives the mass and the time that this design is compared with.

\subsection*{Settings of This Study}
In the studies of this paper, a design keeps the member stress within $\sigma_\mathrm{allow} = 250$\,MPa, the frame buckling load fraction within $u_{b,\mathrm{allow}} = 0.67$, the member buckling load fraction within 1 and the tip deflection within $u_{\max} = 0.25$\,m, with areas from $A_{\min} = 20$\,mm$^2$ to $A_{\max} = 500$\,mm$^2$ and at most a factor of four between the areas at a joint ($r_{\max} = 4$). The area update aims at $\sigma_\mathrm{target} = 200$\,MPa and at a member buckling load fraction of $u_{b,\mathrm{allow}} = 0.67$, with $\eta = 0.5$ and $\beta = 1$, or $\beta = 0.5$ in the designs for the loss of any joint, and starts from uniform areas of 100\,mm$^2$. The mass has settled when it varies by less than 1\,\% over five steps. A joint hit removes every joint within 20\,mm of the hit joint. The graph estimate builds its frame buckling basis from the six lowest frame buckling modes of the intact design under the three load cases with the largest frame buckling load fraction, and it flags a damaged state whose graph estimate of the largest ratio to a limit ($u$) exceeds 0.9. In the design for the loss of any joint, the frame buckling rule looks at the six lowest frame buckling modes of each load case and thickens the members that together hold 90\,\% of the strain energy of each mode whose load fraction is above the allowed value.

\subsection*{Timing}
The FEM and the graph tools were timed on the same computer with the same sparse solver, and each study records the time of its own steps as it runs (\SIlink{Section}{sec:timing}).
}

\showmatmethods{}

\acknow{The authors thank the faculty and students within the NSF Center for Complex Particle Systems (COMPASS) for helpful discussions and guidance on graph-theoretic methods. This material is based upon work supported by the National Science Foundation under Award No. 2243104.}

\showacknow{}

\clearpage
\onecolumn
\normalfont\normalsize
\setcounter{figure}{0}\setcounter{table}{0}\setcounter{equation}{0}
\renewcommand{\thefigure}{S\arabic{figure}}\renewcommand{\thetable}{S\arabic{table}}\renewcommand{\theequation}{S\arabic{equation}}
\renewcommand{\theHfigure}{S\arabic{figure}}\renewcommand{\theHtable}{S\arabic{table}}\renewcommand{\theHequation}{S\arabic{equation}}
\renewcommand{\topfraction}{0.9}\renewcommand{\bottomfraction}{0.8}\renewcommand{\textfraction}{0.07}\renewcommand{\floatpagefraction}{0.85}
\setcounter{topnumber}{3}\setcounter{bottomnumber}{2}\setcounter{totalnumber}{5}
\phantomsection
\noindent{\titlefont Appendix\par}
\vskip 12pt

This appendix supports the main text section by section. Fig.~\ref{SI-fig:studies} in Section~5 shows the four design studies step by step and is a good place to review the implementation, while Table~\ref{SI-tab:terms} gives the terms used throughout.

\begin{table}[!htbp]
\centering
\caption{Terms used in this appendix, in the order in which the main text introduces them.}
\label{SI-tab:terms}
\small
\begin{tabular}{@{}L{3.6cm}L{12.6cm}@{}}
\toprule
Term & Meaning \\
\midrule
Lattice, member, joint, cell & A lattice is a structure of slender straight members that meet at joints. A cell is one unit of its pattern, so smaller cells mean more members. \\
Wingbox & The load-carrying structure inside a wing. Here its upper and lower skins are lattices, interior members link the two skins, and it is clamped at the root. \\
Baseline lattices & The three lattices from which the wingbox is built, a square lattice, a graded hexagonal lattice and a disordered Voronoi lattice. \\
Load case & One loading condition of the wing, such as a maneuver or a gust. There are 183. \\
Frame FEM, or the FEM & The complete finite element model and the reference of every comparison. Its members are beams that stretch, bend and twist. \\
GT surrogate FEM & The graph-theoretic (GT) surrogate FEM is a simplified stand-in for the FEM, built on the graph of the lattice. Its joints are pins and its members only stretch, so it gives the member forces cheaply and leaves out bending. \\
Current & The electrical current through each member when the lattice is treated as a circuit, with current fed in at the loaded joints in proportion to their loads and drawn off at the root. It shows where the load travels. \\
Resistance & The electrical resistance of that circuit between the loaded joints and the root, one number per lattice. It rises when a damage cuts load paths. \\
Limits & A design keeps four quantities within their limits under every load case, the stress in each member, the buckling of each member, frame buckling and the deflection of the wing tip. \\
Frame buckling load fraction & The applied load divided by the load at which the lattice as a whole buckles. A value of 1 means buckling, and the limit is 0.67. \\
Area update & One step of an optimization of the member areas. It enlarges the members whose stress or buckling is above its target and thins the others. \\
Reference design & A baseline lattice with its member areas optimized with the FEM for the lowest mass within the limits, with no damage requirement. \\
Joint hit, member fracture & The two kinds of damage. A joint hit removes every joint within 20\,mm of the joint that is hit, together with every member attached to a removed joint, and the rest of the lattice carries the loads of the removed joints. A member fracture removes one member. \\
Damaged state & The lattice after one joint hit or one member fracture. It causes failure when its stress, frame buckling or tip deflection exceeds its limit under any load case. \\
Graph estimate & A cheap prediction of how close a damaged state comes to its limits, from the GT surrogate FEM and one FEM analysis of the intact design. \\
Flag & A damaged state whose graph estimate exceeds 0.9 of a limit is flagged, and the FEM analyzes it. \\
Working set & The list of joint hits that a design for the loss of any joint is strengthened against. \\
One-shot design & Member areas set in a single step from the current, with no optimization. \\
Lattice generation & Laying out a new lattice, with the size of its cells set by the current. \\
Candidates, screening & The candidates are 34 lattices generated with different numbers, sizes and grading of cells. The screening ranks them by the mass of a design for the 183 load cases. \\
Mechanism & A way in which a lattice with pinned joints can move without stretching any member. The GT surrogate FEM cannot analyze an intact lattice that has one, and a joint hit that leaves one is analyzed with the FEM. \\
\bottomrule
\end{tabular}
\end{table}

\section*{1. Wingbox lattices and design load cases}\silabel{1}{SI-sec:lattices}

\subsection*{The three baseline lattices}
Each lattice fills the same wingbox, so that the designs differ only in how the joints are placed and connected. The wingbox is the volume between two flat skins that lie 0.16\,m apart over the swept and tapered planform of the wing, which has a half-span of 4\,m, a root chord of 1\,m, a taper ratio of 0.5 and a quarter-chord sweep of 20$^\circ$. Every lattice has the same joints on the upper skin and on the lower skin. The members of a skin connect the joints of that skin, and interior members connect the two skins. A joint is placed by its position along the span and by its fraction of the local chord, so that the rows of joints follow the taper and the sweep of the planform. The joints at the root are clamped, and the tip deflection is taken at the joint nearest to mid-chord at 98\,\% of the span. Table~\ref{SI-tab:lattices} lists the values that define each lattice.

\begin{figure}[!htbp]
\centering
\includegraphics{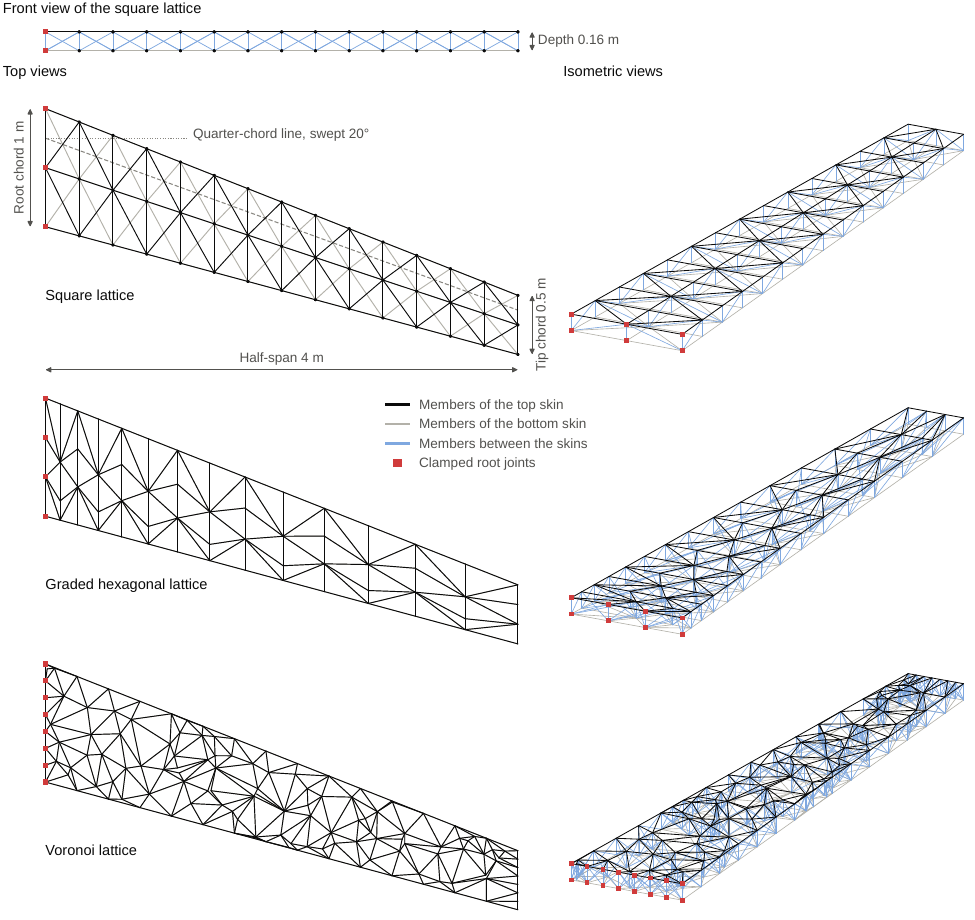}
\caption{The three baseline lattices fill the same swept and tapered wingbox. Top, the front view of the square lattice. Below, the top views (left) and the isometric views (right) of the square, graded hexagonal and Voronoi lattices. The front and top views are drawn to the same scale.}
\label{SI-fig:lattice}
\end{figure}

The square lattice is a regular grid (Fig.~\ref{SI-fig:lattice}). Its joints lie on 15 stations along the span, which divide the span into 14 equal cells, with three joints across the chord at each station. Members run along the chord, along the span and vertically between the two skins. Each rectangular face of a cell also carries one diagonal, in the skins and in the vertical faces along the span and along the chord, and the direction of the diagonal alternates from one cell to the next.

The graded hexagonal lattice has cells that grow from the root to the tip, with staggered rows of joints. The span is divided into 14 cells whose widths grow linearly, so that the cell at the tip is 3.6 times as wide as the cell at the root, and each row has four joints across the chord. In every second row the two interior joints are shifted toward the trailing edge by half a cell, which gives the skins their staggered pattern. The members of a skin run along the chord and along the span, with one diagonal per cell in alternating direction. Between the skins, each joint has a vertical member, and each cell has two diagonals through its interior and one diagonal in each of its four vertical faces.

The Voronoi lattice is built from random points, which gives it a disordered layout with many members at each joint. Ninety seed points are drawn at random over the planform, uniformly along the chord and with a density along the span that falls linearly from 1.3 at the root to 0.7 at the tip. Points on the outline of the planform are added to the seed points, 8 along the root chord, 8 along the tip chord and 16 along each of the leading and trailing edges, so that the lattice reaches the edges of the planform. The seed points are the joints of each skin. Two joints of a skin are connected by a member when their Voronoi cells share an edge, which is the Delaunay triangulation of the seed points \cite{Aurenhammer1991}. Between the skins, each joint has a vertical member and is also connected to the joints of the other skin that lie above or below its three nearest neighbors. Members shorter than 50\,mm are left out. The random number generator starts from a fixed value, so that the same lattice is built in every run.

\begin{table}[!htbp]
\centering
\caption{Values that define the three baseline lattices.}
\label{SI-tab:lattices}
\small
\begin{tabular}{@{}L{2.9cm}L{3.7cm}L{4.3cm}L{4.5cm}@{}}
\toprule
& Square & Graded hexagonal & Voronoi \\
\midrule
Joints & 90 & 120 & 268 \\
Joints of one skin & 15 stations along the span, 3 joints across the chord & 15 rows along the span, 4 joints across the chord, every second row shifted by half a cell & 90 random seed points and 44 points on the outline of the planform \\
Grading along the span & Equal cells & Cell width grows linearly, tip cell 3.6 times the root cell & Seed density falls linearly from 1.3 at the root to 0.7 at the tip \\
Members of a skin & Along the chord and the span, one diagonal per cell & Along the chord and the span, one diagonal per cell & Delaunay triangulation of the points \\
Members between the skins & A vertical member at each joint, one diagonal in each vertical face & A vertical member at each joint, two diagonals through each cell, one diagonal in each vertical face & A vertical member at each joint, and members to the other skin at the three nearest neighbors \\
\bottomrule
\end{tabular}
\end{table}

\subsection*{Design load cases}
\begin{figure}[!htbp]
\centering
\includegraphics{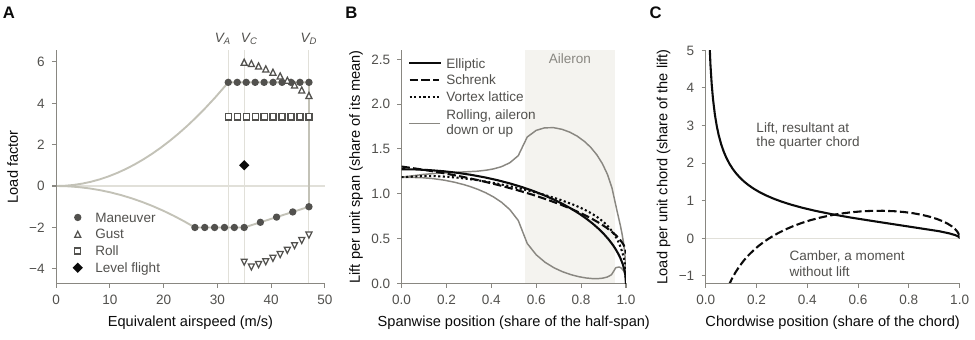}
\caption{The load set loads the lattices upward, downward and in torsion. (\emph{A}) The maneuver and gust conditions lie on the boundary of the flight envelope, where the loads are largest, and the rolling conditions and level flight lie inside it. Each square stands for two rolling conditions, with the aileron down and up. (\emph{B}) The three lift distributions place the lift differently along the span, and a deflected aileron moves it outboard or inboard, shown for the vortex lattice at the design maneuvering speed. (\emph{C}) The lift acts ahead of mid-chord and the camber adds a moment, shown for level flight, so every case carries torsion as well as bending.}
\label{SI-fig:loads}
\end{figure}

The wingbox is designed for 183 load cases, chosen to give a realistic variety of loads for a light aircraft. Each load case is one flight condition, defined by a speed and a load factor (the lift divided by the weight of the aircraft), combined with one way of distributing the lift along the span. With 61 flight conditions and three lift distributions, this gives the 183 load cases. The flight conditions follow the structure of the design load rules for light aircraft \cite{FAR23} for a sample aircraft (Table~\ref{SI-tab:aircraft}). The maneuver and gust conditions lie on the boundary of its flight envelope, where the loads are largest, and the rolling conditions and level flight lie inside it (Fig.~\ref{SI-fig:loads}\emph{A} and Table~\ref{SI-tab:conditions}). The rest of this section gives the details needed to reproduce the loads.

\begin{table}[!htbp]
\centering
\caption{Properties of the sample aircraft from which the load cases are derived. Speeds are equivalent airspeeds.}
\label{SI-tab:aircraft}
\small
\begin{tabular}{@{}L{7.2cm}L{8.2cm}@{}}
\toprule
Quantity & Value \\
\midrule
Aircraft mass & 100\,kg, each wing carrying half of the lift \\
Half-span, root chord, taper ratio, quarter-chord sweep & 4\,m, 1\,m, 0.5, 20$^\circ$ \\
Wing area, aspect ratio, mean chord & 6\,m$^2$, 10.7, 0.75\,m \\
Limit load factors of the maneuvers & $n_1 = 5$ and $n_3 = -0.4\,n_1 = -2$ \\
Largest and smallest lift coefficient & 1.3 and $-0.8$ \\
Drag polar & $C_{D0} = 0.02$, Oswald efficiency 0.8 \\
Mean line of the airfoil & NACA 2412, zero-lift angle $-2.1^\circ$, moment coefficient $-0.053$ \\
Lift-curve slope of the wing (vortex lattice) & 4.87 per radian \\
Stall speed $V_S$ & 14.3\,m/s \\
Design maneuvering speed $V_A$ & 32.0\,m/s \\
Design cruising speed $V_C$ & 35.0\,m/s \\
Design diving speed $V_D$ & 47.0\,m/s \\
Speed of the negative stall corner $V_G$ & 25.8\,m/s \\
Gust alleviation factor & 0.51, with a mass ratio of 7.45 \\
Aileron & 55 to 95\,\% of the half-span, 25\,\% of the chord, up to 20$^\circ$ \\
\bottomrule
\end{tabular}
\end{table}

\begin{table}[!htbp]
\centering
\caption{The 61 flight conditions of the load set, grouped by the line of the flight envelope on which they lie, with the number of conditions on each line and their ranges of speed, load factor and aileron deflection. Speeds are equivalent airspeeds.}
\label{SI-tab:conditions}
\small
\begin{tabular}{@{}L{4.5cm}rL{1.8cm}L{2.1cm}L{2.2cm}L{2.2cm}@{}}
\toprule
Line of the flight envelope & Conditions & Speeds & Speed (m/s) & Load factor & Aileron (deg) \\
\midrule
Maneuver, positive load factor & 10 & $V_A$ to $V_D$ & 32.0 to 47.0 & 5.0 & \\
Maneuver, negative load factor & 10 & $V_G$ to $V_D$ & 25.8 to 47.0 & $-$2.0 to $-$1.0 & \\
Gust, upward & 10 & $V_C$ to $V_D$ & 35.0 to 47.0 & 4.4 to 6.0 & \\
Gust, downward & 10 & $V_C$ to $V_D$ & 35.0 to 47.0 & $-$3.9 to $-$2.4 & \\
Roll, aileron down & 10 & $V_A$ to $V_D$ & 32.0 to 47.0 & 3.3 & 4.5 to 20.0 \\
Roll, aileron up & 10 & $V_A$ to $V_D$ & 32.0 to 47.0 & 3.3 & $-$20.0 to $-$4.5 \\
Level flight & 1 & $V_C$ & 35.0 & 1.0 & \\
\bottomrule
\end{tabular}
\end{table}

Since maneuvers, gusts and rolling of both signs are included, the lattice is loaded upward, downward and in torsion. Ten conditions sample the positive maneuver line between the design maneuvering speed and the design diving speed at the limit load factor. Another ten conditions sample the negative maneuver line, with the negative limit load factor up to the design cruising speed and a load factor that rises linearly to $-1$ at the diving speed. Ten upward and ten downward gusts lie between the cruising and diving speeds, with the gust velocity $U$ falling linearly from 50 to 25\,ft/s and the load factor of the gust formula \cite{Pratt1954},
\begin{equation}
n = 1 \pm \frac{k_g\, \rho_0\, U V a}{2\,(W/S)}, \qquad k_g = \frac{0.88\,\mu}{5.3 + \mu}, \qquad
\mu = \frac{2\,(W/S)}{\rho_0\, \bar c\, a\, g},
\label{SI-eq:gust}
\end{equation}
limited by the stall lines, where $V$ is the equivalent airspeed, $\rho_0$ the air density at sea level, $a$ the lift-curve slope of the wing, $W/S$ the wing loading, $\bar c$ the mean chord and $g$ the acceleration of gravity. For rolling, ten speeds between the maneuvering and diving speeds each carry one condition with the aileron down and one with the aileron up, at two thirds of the limit load factor. The aileron takes its full deflection at the maneuvering speed and less at higher speeds, so that the roll rate stays the same up to the cruising speed and then falls linearly to one third of that roll rate at the diving speed. The last condition is level flight at the cruising speed.

Three lift distributions place the lift differently along the span, so that no design is tuned to one lift distribution (Fig.~\ref{SI-fig:loads}\emph{B}). The three lift distributions are the elliptic distribution, the approximation of Schrenk \cite{Schrenk1940}, which averages the elliptic and the chord distributions, and a vortex-lattice method with one chordwise row of horseshoe vortices on the swept and tapered planform \cite{KatzPlotkin2001}. In a rolling condition the aileron adds the lift increment of the same vortex lattice, where the deflection enters as a change of the local angle of attack by the flap effectiveness of thin-airfoil theory \cite{KatzPlotkin2001}, along with a moment increment over the aileron span \cite{FAR23}.

Along the chord the loads follow thin-airfoil theory, so every case carries torsion as well as bending (Fig.~\ref{SI-fig:loads}\emph{C}). The lift of each spanwise strip acts with the chordwise loading of a flat plate, whose resultant sits at the quarter chord, while the camber adds a loading with no lift and a nose-down moment, with the shape of a parabolic camber line and the moment coefficient of the mean line \cite{Anderson2017,KatzPlotkin2001}. Each case also carries the chordwise component of the aerodynamic force. With the lift coefficient $C_L$ of the condition, the angle of attack $\alpha = C_L/a + \alpha_0$ and the drag coefficient $C_D = C_{D0} + C_L^2/(\pi e A)$, the forces normal to the chord and along it have the coefficients
\begin{equation}
c_n = C_L \cos\alpha + C_D \sin\alpha, \qquad c_c = C_D \cos\alpha - C_L \sin\alpha,
\label{SI-eq:inplane}
\end{equation}
where $\alpha_0$ is the zero-lift angle, $e$ the Oswald efficiency and $A$ the aspect ratio, and each joint receives the chordwise force $c_c/c_n$ times its lift.

Every lattice and every model receives the same loads. To achieve this, the planform is divided into 800 by 100 cells and the load of each cell goes to the nearest joint of each skin, half to the upper and half to the lower skin. The lift of a case is then scaled to its target, which is the load factor times half the weight of the aircraft plus the lift increment of the aileron.

\section*{2. Frame FEM and GT surrogate FEM}\silabel{2}{SI-sec:fem}

\subsection*{Checks of the frame FEM and of the GT surrogate FEM}
The FEM of this work is our own beam solver, called the frame FEM. The first check is of the frame FEM against MSC Nastran, a commercial FEM solver that is widely used in the aerospace industry, and the second check is of the graph-theoretic (GT) surrogate FEM against the frame FEM. Both checks use natural frequencies, since the natural frequencies of a model depend on its stiffness, its supports and its mass together.

The frame FEM reproduces the natural frequencies of MSC Nastran, which supports the use of the frame FEM as the reference of every comparison in this work. For frame buckling the frame FEM computes the six lowest roots of each load case by the Lanczos method, as a buckling subcase of MSC Nastran does, and a structure with at most 350 degrees of freedom is solved by a dense eigenvalue solution. The check is made on the three reference designs. Each reference design was written as an MSC Nastran model with four bar elements per member, the section properties of its solid circular rod, the coupled mass and the root joints clamped, and the natural frequencies of this model were computed with solution 103 of MSC Nastran 2020 \cite{MSCNastran2020Numerical}. The frame FEM computes the same natural frequencies from its stiffness and the consistent mass of its beam elements \cite{Przemieniecki1968}. The natural frequencies of the frame FEM and of MSC Nastran differ by less than 0.003 percent on all 12 frequencies, which are the four lowest global modes of each of the three reference designs, and the mode shapes of the two solvers coincide (Table~\ref{SI-tab:modes}). The likeness of two mode shapes is measured by the modal assurance criterion (MAC) \cite{Allemang2003}, which is 0 for unrelated shapes and 1 for identical shapes, and the MAC between the mode shapes of the frame FEM and of MSC Nastran is at least 0.999999. For two mode shapes $\boldsymbol{\phi}_a$ and $\boldsymbol{\phi}_b$ of joint displacements,
\begin{equation}
\mathrm{MAC} = \frac{\left(\boldsymbol{\phi}_a^\mathsf{T} \mathbf{W} \boldsymbol{\phi}_b\right)^2}
{\left(\boldsymbol{\phi}_a^\mathsf{T} \mathbf{W} \boldsymbol{\phi}_a\right)
\left(\boldsymbol{\phi}_b^\mathsf{T} \mathbf{W} \boldsymbol{\phi}_b\right)},
\label{SI-eq:mac}
\end{equation}
with $\mathbf{W}$ the diagonal matrix of the joint masses, half of the mass of each member at each of its joints. Local modes, in which single members vibrate between their joints, are set aside.

The check against MSC Nastran covers the stiffness, the supports and the mass of the frame FEM. Frame buckling uses one more ingredient, the geometric stiffness of the beam element, for which the frame FEM takes the standard consistent matrix \cite{Przemieniecki1968}. For the load cases that govern the three reference designs, the frame FEM and MSC Nastran (solutions 101 and 105) agree on the tip deflection and the largest member stress to within 0.0001\,\% and on the lowest frame buckling load factor to within 0.02\,\%.

\begin{table}[!htbp]
\centering
\caption{Natural frequencies (in Hz) of the four lowest global modes of the three reference designs, computed with the frame FEM, MSC Nastran, the GT surrogate FEM and the frame FEM with its mass lumped at the joints. Axial share, the share of the strain energy of the frame FEM mode held in the stretching of the members. $\Delta$, the difference in natural frequency from the frame FEM, except under MSC Nastran, where it is the difference of the frame FEM from MSC Nastran.}
\label{SI-tab:modes}
\footnotesize
\setlength{\tabcolsep}{3.5pt}
\begin{tabular}{@{}clrrrrrrrr@{}}
\toprule
& & Axial & Frame & \multicolumn{2}{c}{MSC Nastran} & \multicolumn{3}{c}{GT surrogate FEM} & Lumped \\
\cmidrule(lr){5-6}\cmidrule(lr){7-9}
Mode & Shape & share (\%) & FEM (Hz) & (Hz) & $\Delta$ (\%) & (Hz) & $\Delta$ (\%) & MAC & mass, $\Delta$ (\%) \\
\midrule
\multicolumn{10}{l}{\emph{Square design}, 6,210 degrees of freedom in the frame models and 252 in the surrogate} \\
1 & First out-of-plane bending & 99 & 13.353 & 13.353 & $-0.0001$ & 13.327 & $-0.19$ & 1.000 & $-0.09$ \\
2 & Second out-of-plane bending & 93 & 49.026 & 49.026 & $-0.0002$ & 50.189 & $+2.37$ & 0.999 & $+2.51$ \\
3 & First in-plane bending & 95 & 51.574 & 51.574 & $+0.0001$ & 52.400 & $+1.60$ & 1.000 & $+1.77$ \\
4 & First torsion & 86 & 60.185 & 60.186 & $-0.0026$ & 58.537 & $-2.74$ & 0.999 & $-2.43$ \\
\addlinespace
\multicolumn{10}{l}{\emph{Graded hexagonal design}, 10,230 degrees of freedom in the frame models and 336 in the surrogate} \\
1 & First out-of-plane bending & 99 & 9.431 & 9.431 & $-0.0000$ & 9.410 & $-0.22$ & 1.000 & $-0.09$ \\
2 & First in-plane bending & 88 & 38.036 & 38.036 & $-0.0001$ & 39.749 & $+4.50$ & 0.999 & $+4.57$ \\
3 & Second out-of-plane bending & 86 & 42.106 & 42.106 & $-0.0002$ & 43.877 & $+4.20$ & 0.996 & $+4.35$ \\
4 & First torsion & 62 & 53.577 & 53.578 & $-0.0023$ & 55.851 & $+4.24$ & 0.987 & $+4.51$ \\
\addlinespace
\multicolumn{10}{l}{\emph{Voronoi design}, 25,380 degrees of freedom in the frame models and 756 in the surrogate} \\
1 & First out-of-plane bending & 99 & 8.999 & 8.999 & $-0.0000$ & 8.930 & $-0.77$ & 1.000 & $-0.12$ \\
2 & Second out-of-plane bending & 92 & 34.953 & 34.953 & $-0.0001$ & 33.094 & $-5.32$ & 0.989 & $-0.61$ \\
3 & First in-plane bending & 99 & 37.164 & 37.164 & $+0.0000$ & 37.194 & $+0.08$ & 1.000 & $+0.19$ \\
4 & First torsion & 96 & 50.190 & 50.191 & $-0.0015$ & 47.787 & $-4.79$ & 0.986 & $-3.49$ \\
\bottomrule
\end{tabular}
\end{table}

\begin{figure}[!htbp]
\centering
\includegraphics{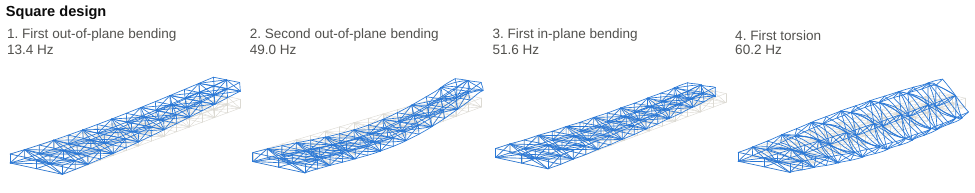}
\caption{The lowest modes of the lattice are those of a wing, and the frame FEM, MSC Nastran and the GT surrogate FEM find them alike. The four lowest global modes of the square design with the frame FEM, over the undeformed lattice in gray. MSC Nastran and the GT surrogate FEM give the same shapes on all three designs (Table~\ref{SI-tab:modes}).}
\label{SI-fig:modes}
\end{figure}

The GT surrogate FEM finds the same global modes as the frame FEM. To compute natural frequencies, the surrogate uses its pin-jointed stiffness with the joint masses ($\mathbf{W}$), and each frame FEM mode is paired with the surrogate mode that is most like it, which is the surrogate mode with the largest MAC. The natural frequencies of the surrogate are within 0.1 to 5.3 percent of the natural frequencies of the frame FEM on these modes, with similar mode shapes (MAC of 0.985 or more), and the lowest bending mode agrees within one percent on every design (Table~\ref{SI-tab:modes} and Fig.~\ref{SI-fig:modes}). The surrogate differs from the frame FEM in two ways, since the surrogate places the mass at the joints and the joints of the surrogate are pins. In order to see which of these two differences causes the differences in natural frequency, one extra model was run, which is the frame FEM with the mass placed at the joints as in the surrogate (last column of Table~\ref{SI-tab:modes}). On the square and graded hexagonal designs, the natural frequencies of the extra model differ from the natural frequencies of the frame FEM by nearly as much as the natural frequencies of the surrogate do, so the placement of the mass explains the differences on these two designs. On the Voronoi design the extra model stays closer to the frame FEM than the surrogate does, which indicates that the pin joints of the surrogate matter on the Voronoi design as well. While the designs of this work carry no requirement on natural frequency, the surrogate computes the four lowest global modes 61 to 113 times faster than the frame FEM, so a requirement on natural frequency could be evaluated with the surrogate.

Four beam elements per member are enough for the frame FEM (Table~\ref{SI-tab:mesh}). Each member of the frame FEM is divided into beam elements, where more elements give a more accurate result at a higher cost. To choose the number of elements, the largest stress, the tip deflection and the frame buckling load fraction (the applied load divided by the load at which the lattice as a whole buckles) of the three reference designs under the 183 load cases were computed with one, two, four and eight elements per member. The stress and the tip deflection change by 0.3 percent at most. The frame buckling load fraction changes by less than 0.1 percent from four to eight elements and is 24 to 26 percent lower with one element than with four, since one element per member overestimates the buckling load of a member that bows between its joints.

\begin{table}[!htbp]
\centering
\caption{Largest member stress (in MPa), frame buckling load fraction (no unit) and tip deflection (in mm) over the 183 load cases of the three reference designs, computed with the frame FEM at one, two, four and eight beam elements per member.}
\label{SI-tab:mesh}
\small
\begin{tabular}{@{}lrrrrr@{}}
\toprule
Design & Elements per member & Degrees of freedom & Stress (MPa) & Frame buckling load fraction & Tip deflection (mm) \\
\midrule
Square & 1 & 504 & 93.5 & 0.386 & 77.4 \\
& 2 & 2,406 & 93.5 & 0.507 & 77.4 \\
& 4 & 6,210 & 93.5 & 0.512 & 77.4 \\
& 8 & 13,818 & 93.5 & 0.512 & 77.4 \\
\addlinespace
Graded hexagonal & 1 & 672 & 198.9 & 0.405 & 104.9 \\
& 2 & 3,858 & 198.9 & 0.528 & 104.9 \\
& 4 & 10,230 & 198.9 & 0.533 & 104.9 \\
& 8 & 22,974 & 198.9 & 0.533 & 104.9 \\
\addlinespace
Voronoi & 1 & 1,512 & 164.4 & 0.351 & 75.2 \\
& 2 & 9,468 & 164.1 & 0.471 & 75.2 \\
& 4 & 25,380 & 164.0 & 0.476 & 75.2 \\
& 8 & 57,204 & 164.0 & 0.476 & 75.2 \\
\bottomrule
\end{tabular}
\end{table}

\subsection*{A design model from a network formulation}
The GT surrogate FEM gives the force in every member of a lattice at low cost. The GT surrogate FEM starts from the formulation of ref.~\citenum{OrtizTavarez2025}, which gives the response of a spring network to a load. In order to be used in design, the surrogate also has to return the stress and the buckling of each member, handle many load cases and damaged lattices, and indicate when it cannot be used. The stiffness matrix of the surrogate is assembled from the compatibility matrix, which holds the direction of each member at its two joints, and the member stiffnesses $EA_e/L_e$, so that the member areas enter as variables. This stiffness matrix is factorized once per structure with the same sparse symmetric factorization as the frame FEM, and all load cases are solved on this one factorization, since the factorization is the costly part of a solve and each further load case on the same factorization is cheap. The surrogate and the frame FEM both run the test of numerical conditioning that MSC Nastran runs on each factorization \cite{MSCNastran2020Numerical}, so that the two models are timed alike. From the member forces ($N_e$) the surrogate returns the member stress $|N_e|/A_e$. For a compressed member the surrogate also returns the compressive force divided by the Euler buckling load of the member with pinned ends, $\pi^2 E I_e/L_e^2$ with $I_e = A_e^2/(4\pi)$ for a solid circular section. Each damaged lattice is solved as a new model, and the joints that the damage cuts off from the root are held fixed.

A damage may leave part of the pin-jointed model free to move without stretching any member. Such a free motion is called a mechanism, and the surrogate could then not be solved. To prevent this, a weak spring of $10^{-6}$ times the median member stiffness is attached to every degree of freedom of the surrogate in the graph estimate of damaged states, which keeps the surrogate solvable when a damage leaves a small part of the lattice loose. The same weak springs are added to the surrogate model of the intact lattice, so that the results for the damaged lattice and for the intact lattice are comparable. An intact lattice with a mechanism is a different case. Such a lattice relies on the bending of its members, which the surrogate leaves out, and the surrogate is therefore not used on such a lattice. Whether the surrogate can be used on a lattice follows from the number of mechanisms of the lattice, which is the number of free degrees of freedom minus the rank of the compatibility matrix \cite{Pellegrino1986}. The three baseline lattices have no mechanism, and the screening sets aside the candidates that have one (Section~5). For the natural frequencies the surrogate takes the joint masses of the check against the frame FEM.

\section*{3. Graph measures of load paths and damage}\silabel{3}{SI-sec:graph}

The graph methods behind this work were developed to analyze networks, so each method had to be extended in order to design a structure with it. Table~\ref{SI-tab:developments} lists what each tool rests on and what this work set up or added, and Sections~2 to 5 give the details that the main text leaves out.

\begin{table}[!htbp]
\centering
\caption{The graph tools of this work, with the method that each tool rests on, what this work set up or added to that method, and the result that each tool was compared with.}
\label{SI-tab:developments}
\footnotesize
\begin{tabular}{@{}L{2.5cm}L{3.9cm}L{5.3cm}L{3.4cm}@{}}
\toprule
Tool & Rests on & Set up or added in this work & Compared with \\
\midrule
Load paths from the current & Current flow in networks \cite{Kirchhoff1847,Brandes2005,Newman2005} & Every loaded joint feeds in current in proportion to its load, and the root is the ground. The conductance of a member is $EA_e/L_e$. Many load cases are combined into one value per member (Eq.~\ref{SI-eq:demand}). & Member stress of the FEM (Table~\ref{SI-tab:paths}) \\
\addlinespace
Resistance after damage & Effective resistance \cite{KleinRandic1993}, Sherman--Morrison formula \cite{Hager1989}, monotonicity \cite{DoyleSnell1984} & The resistance before and after a joint hit is measured at the same loaded joints. The change after every member fracture comes from one factorization. & FEM analysis of every joint hit (main text, Fig.~2\emph{B}) and FEM statics of every member removal (main text, Fig.~2\emph{C}) \\
\addlinespace
GT surrogate FEM & Linear response of spring networks \cite{OrtizTavarez2025} & Lattices in three dimensions with the member areas as variables. Many load cases on one factorization. Member stress and member buckling. Damaged states, with weak springs against mechanisms. A count of mechanisms that tells when the model applies. Joint masses for the natural frequencies. & Member forces and tip deflection of the FEM (main text, Fig.~2\emph{D}), natural frequencies (Table~\ref{SI-tab:modes}) \\
\addlinespace
Stress estimate of a damaged state & Corrections of a low-fidelity model \cite{Chang1993,Eldred2004} & The surrogate stress of the damaged state is corrected with one FEM analysis of the intact design, for each member and load case. & FEM analysis of every damaged state \\
\addlinespace
Frame buckling estimate of a damaged state & Rayleigh--Ritz estimates \cite{Bathe2014}, component modes \cite{CraigBampton1968} & The damaged lattice buckles in a combination of the buckling shapes of the intact design, with the joints next to the damage free to move on their own. & FEM analysis of every damaged state \\
\addlinespace
Optimization with the surrogate & Fully stressed design \cite{Haftka1992,Patnaik1993}, member buckling \cite{Khot1977} & The surrogate gives the member forces in every step, and one FEM analysis confirms the design. & FEM optimization \\
\addlinespace
One-shot design & Stress-ratio scaling \cite{Haftka1992} & Member areas in proportion to the current of Eq.~\ref{SI-eq:demand}, scaled with two surrogate analyses, with a lower bound from the Euler buckling load of each compressed member. It is the starting point of the lattice generation, and it sets the member areas of the feasible candidates from the screening study before the GT surrogate FEM optimizes them. & FEM optimization \\
\addlinespace
Design for the loss of any joint & Fail-safe optimization \cite{Stolpe2019} & The working set is built from the graph estimate of every joint hit in every step. The FEM analyzes the hits that the graph estimate flags and the hits that leave a mechanism, and the members of a hit that fails are enlarged. & Design with the FEM only (Table~\ref{SI-tab:failsafe}) \\
\addlinespace
Lattice laid out by the current & Maximum flow \cite{FordFulkerson1956} & The cell size follows the profile of the current along the span. The paths from each joint to the root that share no member are counted. & FEM optimization of the generated lattices \\
\addlinespace
Screening of candidates & Latin hypercube sampling \cite{McKay1979} & Candidates are ranked by the mass of their one-shot design after further optimization with the GT surrogate FEM, and one FEM analysis verifies the design of each candidate. Candidates with a mechanism are set aside. & FEM optimization of every candidate \\
\bottomrule
\end{tabular}
\end{table}

\subsection*{Loads as current sources}
Current-based measures of networks send a unit current between pairs of nodes \cite{Brandes2005,Newman2005}, whereas a structure has distributed loads and a support. For this reason, every loaded joint is treated here as a current source in proportion to its vertical load, and the root is the ground. One solve per load case gives the current through every member, and this current stands for the load paths of that load case. For many load cases, the currents of all load cases are combined into one value per member. With $i_e^{(c)}$ the current through member $e$ under load case $c$ on the lattice with uniform members,
\begin{equation}
d_e = \max_c \frac{|i_e^{(c)}|}{\max_{e'} |i_{e'}^{(c)}|},
\label{SI-eq:demand}
\end{equation}
which is the largest share of the peak current that the member carries in any load case. This value is called the current value of the member ($d_e$). Two tools of Section~5 start from the current value, namely the one-shot design, which sets the member areas, and the layout of a lattice by the current.

\subsection*{Load paths from the current and from shortest paths}
The current is a better guide to the load paths than a count of shortest paths once the load spreads over many paths. The current is the electrical current through each member when the lattice is treated as a circuit, with current fed in at the loaded joints and drawn off at the root. In graph terms, the current through a member is the current-flow betweenness (CFB) of that member \cite{Brandes2005,Newman2005}, with the loaded joints as the sources and the root as the sink. The count of shortest paths is a simpler graph measure, the edge betweenness centrality (EBC) \cite{Freeman1977,Brandes2001} over the shortest paths from the loaded joints to the root. For each member, the count of shortest paths gives how much of the load would pass through that member if the load of every loaded joint took the shortest path to the root. Since a path is shorter when its members are short and thick, each member counts on a path as its length divided by its area, and each loaded joint counts in proportion to its vertical load. On each baseline lattice with uniform members, the current and the count of shortest paths are compared with the member stress of the frame FEM under each of the 183 load cases, using the Pearson correlation over the members (Table~\ref{SI-tab:paths}). On the square lattice, whose loads run along straight rows of members, the count of shortest paths follows the member stress more closely than the current does, while on the graded hexagonal and Voronoi lattices the current follows the member stress more closely. A likely reason is that shortest paths gather the load on a few members, while the current, like the load, divides among all available paths.

\begin{table}[!htbp]
\centering
\caption{Pearson correlation (no unit) of the current and of the count of shortest paths with the member stress of the frame FEM, as the median and the range over the 183 load cases, for the three baseline lattices with uniform members.}
\label{SI-tab:paths}
\small
\begin{tabular}{@{}lrlrl@{}}
\toprule
& \multicolumn{2}{c}{Current} & \multicolumn{2}{c}{Count of shortest paths} \\
\cmidrule(lr){2-3}\cmidrule(lr){4-5}
Lattice & Median & Range & Median & Range \\
\midrule
Square & 0.85 & 0.82 to 0.90 & 0.92 & 0.84 to 0.94 \\
Graded hexagonal & 0.83 & 0.80 to 0.85 & 0.75 & 0.72 to 0.80 \\
Voronoi & 0.78 & 0.76 to 0.84 & 0.67 & 0.60 to 0.70 \\
\bottomrule
\end{tabular}
\end{table}

\subsection*{Resistance and the size of the model}
The speedup of the resistance over the FEM tends to grow with the size of a three-dimensional lattice and falls as a planar network grows (main text, Fig.~2\emph{C}). To measure this speedup, the wingbox and the three lattices from other fields drawn in Fig.~1\emph{A} of the main text were built at several sizes, all with uniform members. The wingbox was built with finer cells in every direction, the shoe midsole with smaller cells, the bone scaffold with more Voronoi seeds and the planar nanowire network as a larger square of the same density. The electrical network is timed on the removal of every member in turn, or of 4,096 members chosen at random on the lattices with more members, and this time is scaled to all members. The FEM time of the removal of every member is the median time of three member removals chosen at random, multiplied by the number of members. The electrical network factorizes its matrix once and reuses this one factorization for every member removal, while the FEM builds a new frame model of each damaged lattice and analyzes its statics under one load case, with four beam elements per member (Section~2). The factorization of a three-dimensional model becomes denser as the model grows, so the FEM time of one member removal grows faster than the time of one member removal on the electrical network. On the planar nanowire network the FEM time of one member removal grows almost in proportion to the size of the network, because most of the nodes of the FEM model are points inside a member and their work grows only in proportion to the size. The time of one member removal on the electrical network grows faster than the size of the network, because the factorization of the electrical network becomes denser as the network grows, so the speedup falls as the network grows.

\section*{4. Damaged states and their graph estimate}\silabel{4}{SI-sec:damage}

\subsection*{Loads of the removed joints}
The rest of the lattice carries the loads of the joints that a joint hit removes. The load of each removed joint moves to the surviving joints that were connected to the removed joint by a member, and it is shared among these joints so that the total force and its moment stay the same. With $\mathbf{f}$ the load of the removed joint at the position $\mathbf{x}_r$, each of the $m$ surviving joints, at the position $\mathbf{x}_i$, receives the force
\begin{equation}
\mathbf{f}_i = \frac{\mathbf{f}}{m} + \left(\mathbf{J}^{-1}\mathbf{M}\right) \times \mathbf{d}_i, \qquad \mathbf{M} = (\mathbf{x}_r - \bar{\mathbf{x}}) \times \mathbf{f}, \qquad \mathbf{J} = \sum_{i=1}^{m} \left(|\mathbf{d}_i|^2\,\mathbf{I} - \mathbf{d}_i \mathbf{d}_i^\mathsf{T}\right),
\label{SI-eq:transfer}
\end{equation}
where $\bar{\mathbf{x}}$ is the centroid of the surviving joints, $\mathbf{d}_i = \mathbf{x}_i - \bar{\mathbf{x}}$ is the position of surviving joint $i$ from this centroid and $\mathbf{M}$ is the moment of the load about the centroid. This is how an interpolation element of MSC Nastran (RBE3) with equal weights distributes a load \cite{MSCNastran2020Linear}. When no joint connected to the removed joint survives, or when the surviving joints lie on one line, the joints one member further away are added. The FEM analysis and the graph estimate of a damaged state use the same loads, and a member fracture removes no joint, so that it leaves the loads unchanged.

\subsection*{Bending and frame buckling in the damage estimate}
The graph estimate predicts how close a damaged state comes to its limits on stress, frame buckling and tip deflection, without an FEM analysis of the damaged lattice. The graph estimate solves the GT surrogate FEM on the damaged lattice. Since the surrogate is a truss model, it gives neither the bending stress of the members nor the buckling of the frame, and one FEM analysis of the intact design is therefore used to estimate both the bending stress and the frame buckling of the damaged lattice.

For the stress, two estimates are made for each member and load case, and the larger of the two is kept \cite{Chang1993,Eldred2004}. The first estimate adds a difference to the surrogate stress of the member in the damaged state. This difference is the FEM stress minus the surrogate stress of the same member in the intact design, which is the stress that the surrogate leaves out. The second estimate multiplies the surrogate stress of the member in the damaged state by a ratio, which is the FEM stress divided by the surrogate stress of the same member in the intact design. The ratio is limited to between 1 and 5, so that a member with almost no surrogate stress does not give an extreme value. Keeping the larger of the two estimates makes the graph estimate more likely to flag a damaged state than to miss one. Similarly, the tip deflection of the surrogate on the damaged lattice is scaled by the ratio of the FEM tip deflection to the surrogate tip deflection of the intact design.

Frame buckling is found from an eigenvalue problem that has as many degrees of freedom as the model, which is thousands for the frame FEM of a damaged lattice. The graph estimate makes this eigenvalue problem small by assuming that the damaged lattice buckles in a combination of buckling shapes taken from the intact design, which is known as a Rayleigh--Ritz estimate \cite{Bathe2014}. These intact buckling shapes are the six lowest buckling modes of the intact design under each of the three load cases with the largest frame buckling load fraction, 18 shapes in all. However, a damage lets the lattice buckle locally in ways that the intact design does not. In addition to the 18 intact buckling shapes, the joints next to the damage are therefore left free to move on their own \cite{CraigBampton1968}. For a joint hit, the joints next to the damage are the remaining joints that were connected to a removed joint. For a member fracture, the joints next to the damage are the two end joints of the fractured member and the joints connected to those two end joints. The eigenvalue problem of a damaged state then has only the 18 intact buckling shapes and the free movement of the joints next to the damage as its degrees of freedom. In Eq.~9 of the main text, the second matrix takes its printed form for the buckling modes of the intact design. For the degrees of freedom added at the joints next to the damage, its entries are assembled from the stiffness of the members that remain attached to these joints, as in the FEM. Since a lattice that can deform only in these ways appears stiffer than it is, the graph estimate tends to place a damaged state further from buckling than the FEM does. Two measures compensate for this tendency, namely the free movement of the joints next to the damage and a flag threshold below one.

A damaged state is flagged when its estimated stress, frame buckling load fraction or tip deflection exceeds 0.9 of its limit, and the FEM analyzes the flagged damaged states. The three reference designs together have 2,622 damaged states, of which 367 cause failure in an FEM analysis of every damaged state. The graph estimate flagged 414 damaged states, among them 365 of the 367 that cause failure. A flag threshold of 0.88 would have flagged 428 damaged states and found 366 of the 367, and a threshold of 0.80 would have flagged 509 and found all 367. A damaged state can cause failure while its graph estimate stays below the flag threshold, and such a damaged state needs additional scrutiny. For this reason the joint hits that leave a mechanism are analyzed with the FEM, as described next, and the FEM verifies every design.

\subsection*{Joint hits that leave a mechanism}
A joint hit can leave the pin-jointed graph of the damaged lattice with a mechanism, and such a joint hit is analyzed with the FEM. Around such a damage the frame carries the load by the local bending of its members, which the pin-jointed surrogate leaves out. The number of mechanisms of each damaged lattice is counted as for an intact lattice (Section~2), as the number of free degrees of freedom of the joints that stay connected to the root minus the rank of the compatibility matrix \cite{Pellegrino1986}. The count needs only the layout of the lattice, so it is made once for a lattice, before any design. A mechanism is left by 40 of the 84 joint hits of the square lattice, by 1 of the 112 joint hits of the graded hexagonal lattice and by 4 of the 252 joint hits of the Voronoi lattice. In the design for the loss of any joint, the joint hits that leave a mechanism are sent to the FEM together with the flagged joint hits (Section~5).

\section*{5. The four design studies}\silabel{5}{SI-sec:studies}

\begin{figure}[!htbp]
\centering
\includegraphics{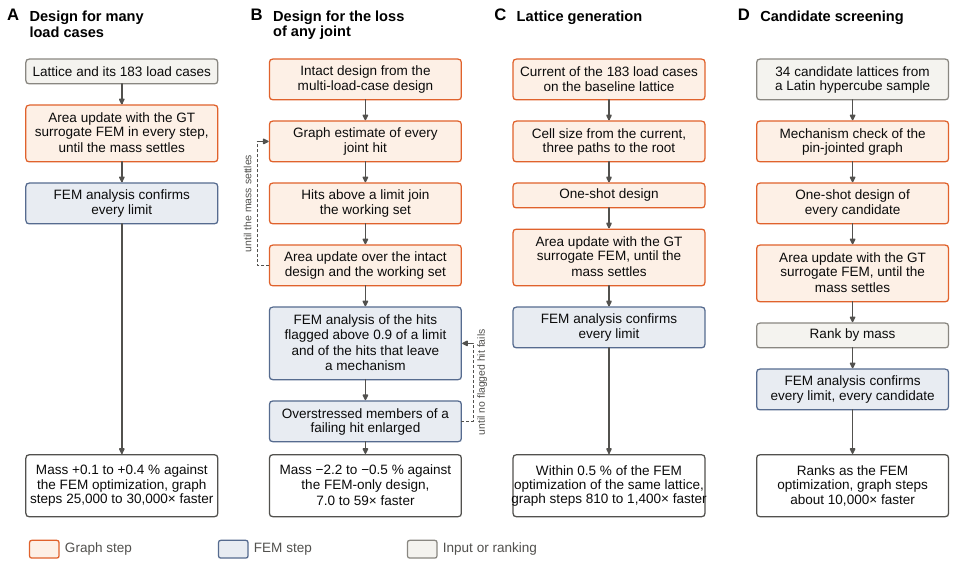}
\caption{In each of the four design studies the graph tools search the design space and the FEM verifies the design. (\emph{A}) Design for many load cases, Fig.~4\emph{A} of the main text. (\emph{B}) Design for the loss of any joint, Fig.~4\emph{B}. (\emph{C}) Lattice generation, Fig.~4\emph{C}. (\emph{D}) Candidate screening, Fig.~4\emph{D}. Each result is given against the same study with the FEM only, and dashed arrows mark the steps that repeat.}
\label{SI-fig:studies}
\end{figure}

Fig.~\ref{SI-fig:studies} lays out the four design studies of the main text step by step, with the graph steps and the FEM steps marked. Each study ends with an FEM analysis that verifies the design. The graph estimate of every joint hit includes one FEM analysis of the intact design, which gives the stress correction, the buckling modes and the member results that the graph estimate uses (Section~4).

\subsection*{Design for many load cases}
When the GT surrogate FEM supplies the member forces for the area update, the FEM is needed only once, to verify the finished design (Fig.~\ref{SI-fig:studies}\emph{A}). The area update enlarges the members whose stress or member buckling is above its target and thins the other members (Eq.~10 of the main text), and it is the same whether the member forces come from the surrogate or from the FEM. A design is accepted when its mass varies by less than one percent over five steps and an FEM analysis confirms that the design stays within its limits under every load case. If the FEM analysis does not confirm the design, the steps of the optimization go on and the FEM analysis is repeated after at least five more steps. In the six surrogate optimizations of this work, three for many load cases and three in the lattice generation, the first FEM analysis confirmed the design with no change. In these two studies the FEM therefore only verifies a design that the graph tools have completed, and the speedup of the graph steps and the time of the verification are reported separately (Section~6).

The one-shot design is a cheaper alternative that sets the member areas in a single step, with no optimization. Each member area is the minimum area plus a share in proportion to the current value of the member, $A_{\min} + s\,d_e$ with the current value ($d_e$) of Eq.~\ref{SI-eq:demand}. The scale ($s$) is fitted with two surrogate analyses of every load case so that the largest surrogate stress meets the stress target of the area update. Every compressed member then gets at least the area that keeps its largest compressive force within the allowed fraction of its Euler buckling load. The new areas shift the member forces, so the surrogate analysis and this lower bound are applied again until every compressed member is within the allowed fraction. As in the optimization, no member may have more than four times the area of another member at the same joint. In the lattice generation and in the candidate screening, the GT surrogate FEM optimizes the member areas starting from the one-shot design.

\subsection*{Design for the loss of any joint}
A design for the loss of any joint stays within its limits after any one joint hit (Fig.~\ref{SI-fig:studies}\emph{B}). Both the FEM-only design and the design with the graph tools keep a working set, which is the list of joint hits that the design is strengthened against \cite{Stolpe2019}. With the FEM only, two steps repeat. First, an FEM analysis of every joint hit finds the joint hits that cause failure, and these joint hits are added to the working set. Next, the member areas are optimized for the intact design and the joint hits in the working set. The two steps repeat until no joint hit causes failure. With the graph tools, the design for the loss of any joint is a multi-fidelity design, where the graph models do most of the work and the FEM corrects the physics that the graph models lack. The graph tools build the working set with the graph estimate in place of the FEM analysis of every joint hit. Starting from the intact design for many load cases, each step makes the graph estimate of every joint hit, adds to the working set the joint hits whose graph estimate exceeds a limit, and updates the member areas for the intact design and the joint hits in the working set. Each time the graph estimate of every joint hit is made, it needs one FEM analysis of the intact design. This one FEM analysis is shared by all joint hits, and it gives the stress correction, the buckling modes and the member results of the intact design. Once the mass has settled, the joint hits whose graph estimate exceeds 0.9 of a limit are flagged and analyzed with the FEM, together with the joint hits that leave a mechanism (Section~4). The overstressed members of the flagged joint hits that fail are then enlarged, and the graph estimate of every joint hit is made again, until no flagged joint hit fails. Table~\ref{SI-tab:failsafe} gives the mass and the number of FEM analyses of the design with the graph tools and of the design with the FEM only. The time of the design with the graph tools also includes its graph estimates of every joint hit, so its speedup is smaller than the ratio of the two numbers of FEM analyses. The two designs build working sets of about the same size, with 61, 60 and 22 joint hits with the graph tools against 60, 64 and 28 joint hits with the FEM only, for the square, graded hexagonal and Voronoi lattices. The savings come from the graph tools replacing the FEM analyses of every joint hit, which build the working set, by graph estimates of every joint hit. To confirm that the flags can be relied on, every joint hit of the three designs made with the graph tools was also analyzed with the FEM, and no joint hit exceeded a limit. This test is not part of the process or of its time.

\begin{table}[!htbp]
\centering
\caption{Mass (in kg), added mass (in percent), number of FEM analyses and speedup of the designs for the loss of any joint with the FEM only and with the graph working set, for the three baseline lattices. The added mass is relative to the reference design with no damage requirement, and each FEM analysis covers the 183 load cases.}
\label{SI-tab:failsafe}
\small
\begin{tabular}{@{}lrrrrrrr@{}}
\toprule
& \multicolumn{3}{c}{FEM only} & \multicolumn{3}{c}{Graph working set} & \\
\cmidrule(lr){2-4}\cmidrule(lr){5-7}
Lattice & Mass (kg) & Added (\%) & FEM analyses & Mass (kg) & Added (\%) & FEM analyses & Speedup \\
\midrule
Square & 22.58 & 66.8 & 719 & 22.47 & 66.0 & 95 & 6.99$\times$ \\
Graded hexagonal & 31.06 & 73.3 & 876 & 30.76 & 71.7 & 10 & 59.0$\times$ \\
Voronoi & 23.79 & 20.7 & 738 & 23.26 & 18.0 & 12 & 28.9$\times$ \\
\bottomrule
\end{tabular}
\end{table}

\subsection*{Lattice generation}
The current value ($d_e$) that sets the member areas of the one-shot design can also set where the cells of a lattice go (Fig.~\ref{SI-fig:studies}\emph{C}). The span of the wing is divided into intervals, with 14 intervals for the square and graded hexagonal lattices (one per spanwise cell) and 12 intervals for the Voronoi lattice. The current values of the members of the baseline lattice with uniform members are added up within each interval, which gives a profile of the current along the span. The number of cells per unit span follows this current profile, with at most a factor of four between the largest and the smallest cell. In the square and graded hexagonal lattices the current profile sets the width of the spanwise cells, while in the Voronoi lattice the current profile sets the density of the seeds, which are the random points from which the lattice is built. To count the paths from a joint to the root that share no member, each member is given a capacity of one and the maximum flow from the joint to the root joints is computed \cite{FordFulkerson1956}. In the lattices laid out by the current, every joint keeps at least three paths to the root that share no member, so that every joint stays connected to the root after the loss of any two members.

\subsection*{Candidate screening}
The 34 candidates differ in the number, the size and the grading of their cells, so that the screening is tested on lattices that differ from one another and from the baselines. Each family is sampled by a Latin hypercube \cite{McKay1979}, which spreads the samples evenly over the ranges of the parameters that generate its lattices (Table~\ref{SI-tab:screen}). The cell scales of the square and graded hexagonal lattices set the relative width of the cells at the root and at the tip, with a linear change in between. The density scales of the Voronoi lattice set the number of its seeds (the random points from which the lattice is built) and their relative density at the root and at the tip, while a random number sets their positions. Three Voronoi candidates have a mechanism in their pin-jointed graph. Since the GT surrogate FEM cannot analyze these three candidates, the screening sets them aside.

\begin{table}[!htbp]
\centering
\caption{The 34 candidate lattices of the screening by lattice family, with the ranges of the parameters sampled by the Latin hypercube, the numbers of joints and members, and the number of candidates with a mechanism.}
\label{SI-tab:screen}
\small
\begin{tabular}{@{}L{2.4cm}rL{5.3cm}L{1.6cm}L{1.9cm}r@{}}
\toprule
Family & Candidates & Sampled parameters & Joints & Members & \shortstack[r]{With a\\mechanism} \\
\midrule
Square & 12 & Spanwise cells 10 to 18, joints across the chord 2 to 4, root cell scale 0.6 to 1.0, tip cell scale 2 minus the root cell scale & 56 to 128 & 174 to 478 & 0 \\
Graded hexagonal & 12 & Spanwise cells 10 to 18, chordwise cells 2 to 4, root cell scale 0.4 to 1.0, tip cell scale 1.0 to 2.0 & 72 to 170 & 295 to 785 & 0 \\
Voronoi & 10 & Seed density scale 0.6 to 1.0, root density scale 1.0 to 1.6, tip density scale 0.5 to 1.0, random seed 1 to 999 & 198 to 266 & 957 to 1,315 & 3 \\
\bottomrule
\end{tabular}
\end{table}

The screening does three things for each candidate (Fig.~\ref{SI-fig:studies}\emph{D}). First, the screening counts the mechanisms of the pin-jointed graph of the candidate and sets the candidate aside if there is a mechanism. Second, the screening sets the member areas with the one-shot design for the 183 load cases, further optimized with the GT surrogate FEM, and the mass of this design ranks the candidates. Third, one FEM analysis verifies the design of the candidate.

The screening ranks the other 31 candidates by the mass of their design for the 183 load cases, which takes 0.1 seconds per candidate on average. One FEM analysis then verifies the design of each candidate, and all 31 designs stayed within their limits. For comparison, every candidate was also optimized with the FEM for the 183 load cases, which takes about 9 FEM analyses and 0.3 hours per candidate. The mass of the design has a rank correlation of 0.999 with the mass of the FEM optimization (Fig.~4\emph{D} of the main text), while the graph steps alone are about 10,000 times faster than the FEM optimization of a candidate. With the FEM analysis that verifies the design, which takes about 2 minutes per candidate, the screening is about 9 times faster than the FEM optimization of every candidate (Table~\ref{SI-tab:nocheck}).

\subsection*{Damage analysis on the candidate lattices}

\begin{figure}[!htbp]
\centering
\includegraphics{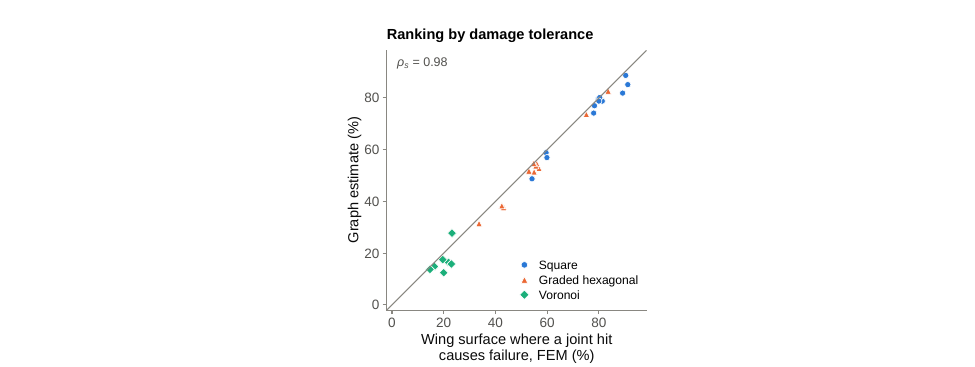}
\caption{The graph estimate ranks the candidate lattices by damage tolerance much as the FEM does. Each point is one of the 31 candidates without a mechanism. Both axes give the share of the wing surface where a joint hit causes failure. The vertical axis is the share from the graph estimate on the design from the graph tools of the candidate, and the horizontal axis is the share from the FEM analysis of every joint hit of the FEM-optimized design of the candidate.}
\label{SI-fig:screening}
\end{figure}

The graph estimate ranks the 31 candidates by damage tolerance much as the FEM does (Fig.~\ref{SI-fig:screening}). Damage tolerance is measured by the share of the wing surface where a joint hit causes failure, so a lower share means a more damage-tolerant lattice. Each candidate is analyzed with one joint hit at each joint, and each joint hit counts in proportion to the part of the wing surface that is nearest to its joint. This part is found by scattering points at random over the planform and assigning each point to its nearest joint. The share was computed in two ways for each candidate, with the graph estimate of every joint hit on the design from the graph tools of the candidate and with an FEM analysis of every joint hit of the FEM-optimized design of the candidate. Since the two shares come from different designs of the same candidate, their levels differ, and the comparison is of how the two shares rank the candidates. The two shares have a rank correlation of 0.98. An interesting observation is that a joint hit caused failure less often on every Voronoi candidate than on any square or graded hexagonal candidate. With this damage analysis included, the screening of one candidate takes the FEM about 4.9 hours, which is the FEM optimization and an FEM analysis of each of about 123 joint hits. The graph tools take about 2.6 minutes, which is the design from the graph tools and the graph estimate of every joint hit, including its one FEM analysis of the intact design. The screening with the damage analysis is therefore about 115 times faster with the graph tools, against about 9 times for the screening without the damage analysis. This is because the FEM needs one more FEM analysis for each joint hit, while the graph tools estimate all joint hits from the one FEM analysis that they already have.

\section*{6. Timing}\silabel{6}{SI-sec:timing}

Every speedup is the time of a task with the FEM divided by the time of the same task with the graph tools, both timed on the same computer with the same sparse factorization routines, and with the frame FEM following the solution steps of MSC Nastran (Section~2). Each study records the time of its own steps as it runs.

In the design for many load cases, in the lattice generation and in the candidate screening, the FEM only verifies a design that the graph tools have completed. For these three studies the main text gives the speedup of the graph steps alone and the speedup with the FEM analysis that verifies the design (Table~\ref{SI-tab:nocheck}). The graph steps alone take a few seconds at most, which is about a thousand to tens of thousands of times faster than the FEM optimization. As a result, the FEM analysis that verifies the design takes about 99 percent of the total time in the lattice generation, about 99.9 percent in the candidate screening and more than 99.9 percent in the design for many load cases. In the multi-fidelity designs the FEM is part of the process, so their speedups include all of their FEM analyses.

\begin{table}[!htbp]
\centering
\caption{Speedup over the FEM optimization (the time with the FEM divided by the time with the graph tools) of the three studies in which the graph steps alone reach a feasible design, for the graph steps alone and with the FEM analysis that verifies the design.}
\label{SI-tab:nocheck}
\small
\begin{tabular}{@{}L{5.2cm}lrr@{}}
\toprule
Study & Lattice & \multicolumn{1}{p{2.2cm}}{\raggedleft Graph steps alone} & \multicolumn{1}{p{3.2cm}}{\raggedleft With the FEM analysis that verifies the design} \\
\midrule
Design for many load cases, optimization with the GT surrogate FEM & Square & 25,200$\times$ & 7.65$\times$ \\
 & Graded hexagonal & 25,300$\times$ & 8.20$\times$ \\
 & Voronoi & 29,500$\times$ & 8.07$\times$ \\
\addlinespace
Lattice generation, with the GT surrogate FEM & Square & 811$\times$ & 4.69$\times$ \\
 & Graded hexagonal & 1,380$\times$ & 8.02$\times$ \\
 & Voronoi & 1,430$\times$ & 13.3$\times$ \\
\addlinespace
Candidate screening, design from the graph tools & 31 candidates & 10,500$\times$ & 8.71$\times$ \\
\bottomrule
\end{tabular}
\end{table}

\renewcommand{\refname}{SI References}


\begin{thebibliography}{10}

\bibitem{Ashby2006}
MF Ashby, The properties of foams and lattices.
\newblock {\em\protect\JournalTitle{Philosophical Transactions of the Royal
  Society A}} \textbf{364}, 15--30 (2006).

\bibitem{Fleck2010}
NA Fleck, VS Deshpande, MF Ashby, Micro-architectured materials: Past, present
  and future.
\newblock {\em\protect\JournalTitle{Proceedings of the Royal Society A}}
  \textbf{466}, 2495--2516 (2010).

\bibitem{Zolfagharian2021}
A Zolfagharian, M Lakhi, S Ranjbar, M Bodaghi, Custom shoe sole design and
  modeling toward {3D} printing.
\newblock {\em\protect\JournalTitle{International Journal of Bioprinting}}
  \textbf{7}, 396 (2021).

\bibitem{Wang2016}
X Wang, et~al., Topological design and additive manufacturing of porous metals
  for bone scaffolds and orthopaedic implants: A review.
\newblock {\em\protect\JournalTitle{Biomaterials}} \textbf{83}, 127--141
  (2016).

\bibitem{Jenett2017}
B Jenett, et~al., Digital morphing wing: Active wing shaping concept using
  composite lattice-based cellular structures.
\newblock {\em\protect\JournalTitle{Soft Robotics}} \textbf{4}, 33--48 (2017).

\bibitem{Pham2019}
MS Pham, C Liu, I Todd, J Lertthanasarn, Damage-tolerant architected materials
  inspired by crystal microstructure.
\newblock {\em\protect\JournalTitle{Nature}} \textbf{565}, 305--311 (2019).

\bibitem{FAA25571}
{Federal Aviation Administration}, Damage-tolerance and fatigue evaluation of
  structure (14 CFR 25.571, Code of Federal Regulations, Title 14, Part 25)
  (2026) accessed 27 October 2026.

\bibitem{Stolpe2019}
M Stolpe, Fail-safe truss topology optimization.
\newblock {\em\protect\JournalTitle{Structural and Multidisciplinary
  Optimization}} \textbf{60}, 1605--1618 (2019).

\bibitem{Berthier2019}
E Berthier, MA Porter, KE Daniels, Forecasting failure locations in
  2-dimensional disordered lattices.
\newblock {\em\protect\JournalTitle{Proceedings of the National Academy of
  Sciences}} \textbf{116}, 16742--16749 (2019).

\bibitem{Pournajar2022}
M Pournajar, M Zaiser, P Moretti, Edge betweenness centrality as a failure
  predictor in network models of structurally disordered materials.
\newblock {\em\protect\JournalTitle{Scientific Reports}} \textbf{12}, 11814
  (2022).

\bibitem{KollmerDaniels2019}
JE Kollmer, KE Daniels, Betweenness centrality as predictor for forces in
  granular packings.
\newblock {\em\protect\JournalTitle{Soft Matter}} \textbf{15}, 1793--1798
  (2019).

\bibitem{ReyesMartinez2025}
MA Reyes-Martinez, et~al., Graph-theoretical description and continuity
  problems for stress propagation through complex strut lattices.
\newblock {\em\protect\JournalTitle{npj Soft Matter}} \textbf{1}, 3 (2025).

\bibitem{Fancher2025}
S Fancher, N Sarpangala, PK Purohit, E Katifori, Analysis of disordered trusses
  using network {L}aplacians.
\newblock {\em\protect\JournalTitle{Soft Matter}} \textbf{21} (2025).

\bibitem{Liu2025}
Y Liu, B Xia, Y Zhou, K Wei, Prediction and reinforcement of fracture-prone
  regions in disordered mechanical metamaterials.
\newblock {\em\protect\JournalTitle{Advanced Materials}} \textbf{38}, e08361
  (2026).

\bibitem{Lumpe2021}
TS Lumpe, T Stankovi{\'c}, Exploring the property space of periodic cellular
  structures based on crystal networks.
\newblock {\em\protect\JournalTitle{Proceedings of the National Academy of
  Sciences}} \textbf{118}, e2003504118 (2021).

\bibitem{Rocks2017}
JW Rocks, et~al., Designing allostery-inspired response in mechanical networks.
\newblock {\em\protect\JournalTitle{Proceedings of the National Academy of
  Sciences}} \textbf{114}, 2520--2525 (2017).

\bibitem{Wu2025}
W Wu, et~al., Layer-by-layer assembled nanowire networks enable
  graph-theoretical design of multifunctional coatings.
\newblock {\em\protect\JournalTitle{Matter}} \textbf{8}, 101870 (2025).

\bibitem{Bastek2022}
JH Bastek, S Kumar, B Telgen, RN Glaesener, DM Kochmann, Inverting the
  structure--property map of truss metamaterials by deep learning.
\newblock {\em\protect\JournalTitle{Proceedings of the National Academy of
  Sciences}} \textbf{119}, e2111505119 (2022).

\bibitem{Dold2023}
D Dold, D Aranguren~van Egmond, Differentiable graph-structured models for
  inverse design of lattice materials.
\newblock {\em\protect\JournalTitle{Cell Reports Physical Science}} \textbf{4},
  101586 (2023).

\bibitem{Yang2025}
Z Yang, et~al., {GraphDGM}: A generative data-driven design approach for frame
  and lattice structures.
\newblock {\em\protect\JournalTitle{Journal of Mechanical Design}}
  \textbf{147}, 101701 (2025).

\bibitem{Kirchhoff1847}
G Kirchhoff, {\"U}ber die {A}ufl{\"o}sung der {G}leichungen, auf welche man bei
  der {U}ntersuchung der linearen {V}ertheilung galvanischer {S}tr{\"o}me
  gef{\"u}hrt wird.
\newblock {\em\protect\JournalTitle{Annalen der Physik und Chemie}}
  \textbf{72}, 497--508 (1847).

\bibitem{Maxwell1864}
JC Maxwell, On the calculation of the equilibrium and stiffness of frames.
\newblock {\em\protect\JournalTitle{The London, Edinburgh, and Dublin
  Philosophical Magazine and Journal of Science}} \textbf{27}, 294--299 (1864).

\bibitem{Kron1944}
G Kron, Tensorial analysis and equivalent circuits of elastic structures.
\newblock {\em\protect\JournalTitle{Journal of the Franklin Institute}}
  \textbf{238}, 399--442 (1944).

\bibitem{FenvesBranin1963}
SJ Fenves, FH Branin, Jr., Network-topological formulation of structural
  analysis.
\newblock {\em\protect\JournalTitle{Journal of the Structural Division}}
  \textbf{89}, 483--514 (1963).

\bibitem{Strang1986}
G Strang, {\em Introduction to Applied Mathematics}.
\newblock (Wellesley-Cambridge Press, Wellesley, MA), (1986) Ch.~2, Equilibrium
  Equations: Sec.~2.3, Electrical Networks, and Sec.~2.4, Structures in
  Equilibrium.

\bibitem{OrtizTavarez2025}
JM Ortiz-Tav{\'a}rez, W Stephenson, X Mao, A unified model for linear responses
  of physical networks.
\newblock {\em\protect\JournalTitle{arXiv preprint arXiv:2508.04616}} (2025).

\bibitem{Brandes2005}
U Brandes, D Fleischer, Centrality measures based on current flow in {\em STACS
  2005: 22nd Annual Symposium on Theoretical Aspects of Computer Science},
  Lecture Notes in Computer Science.
\newblock (Springer, Berlin, Heidelberg), Vol.{} 3404, pp. 533--544 (2005).

\bibitem{KleinRandic1993}
DJ Klein, M Randi{\'c}, Resistance distance.
\newblock {\em\protect\JournalTitle{Journal of Mathematical Chemistry}}
  \textbf{12}, 81--95 (1993).

\bibitem{Hager1989}
WW Hager, Updating the inverse of a matrix.
\newblock {\em\protect\JournalTitle{SIAM Review}} \textbf{31}, 221--239 (1989).

\bibitem{Bathe2014}
KJ Bathe, {\em Finite Element Procedures}.
\newblock (K. J. Bathe, Watertown, MA), 2nd edition, (2014).

\bibitem{Haftka1992}
RT Haftka, Z G{\"u}rdal, {\em Elements of Structural Optimization}.
\newblock (Kluwer Academic Publishers, Dordrecht), 3rd edition, (1992).

\bibitem{Fairclough2023}
HE Fairclough, L He, TB Asfaha, S Rigby, Adaptive topology optimization of
  fail-safe truss structures.
\newblock {\em\protect\JournalTitle{Structural and Multidisciplinary
  Optimization}} \textbf{66}, 148 (2023).

\bibitem{DeshpandeAshbyFleck2001}
VS Deshpande, MF Ashby, NA Fleck, Foam topology: Bending versus stretching
  dominated architectures.
\newblock {\em\protect\JournalTitle{Acta Materialia}} \textbf{49}, 1035--1040
  (2001).

\bibitem{FAR23}
{Federal Aviation Administration}, Airworthiness standards: Normal, utility,
  acrobatic, and commuter category airplanes (14 CFR Part 23, Code of Federal
  Regulations, Title 14, Chapter I, January 1, 2011 edition, U.S. Government
  Printing Office, Washington, DC) (2011) Sections 23.333, 23.335, 23.337,
  23.341, 23.349, and 23.455.

\bibitem{MSCNastran2020Numerical}
MSC Software Corporation, Hexagon, {\em {MSC Nastran} 2020 Service Pack 1
  Numerical Methods User's Guide} (Newport Beach, CA), (2020).

\bibitem{Freeman1977}
LC Freeman, A set of measures of centrality based on betweenness.
\newblock {\em\protect\JournalTitle{Sociometry}} \textbf{40}, 35--41 (1977).

\bibitem{Schneider2025}
J Schneider, M Utzeri, VR Krishnamurthy, E Akleman, S Kumar,
  Topology-engineered piezoresistive lattices with programmable strain sensing,
  auxeticity, and failure modes.
\newblock {\em\protect\JournalTitle{Materials Horizons}} \textbf{12},
  8012--8032 (2025).

\bibitem{Jansen2014}
M Jansen, G Lombaert, M Schevenels, O Sigmund, Topology optimization of
  fail-safe structures using a simplified local damage model.
\newblock {\em\protect\JournalTitle{Structural and Multidisciplinary
  Optimization}} \textbf{49}, 657--666 (2014).

\bibitem{ZhouFleury2016}
M Zhou, R Fleury, Fail-safe topology optimization.
\newblock {\em\protect\JournalTitle{Structural and Multidisciplinary
  Optimization}} \textbf{54}, 1225--1243 (2016).

\bibitem{Khot1977}
NS Khot, VB Venkayya, L Berke, Experiences with minimum weight design of
  structures using optimality criteria methods in {\em 2nd International
  Conference on Vehicle Structural Mechanics}, SAE Technical Paper 770607.
\newblock (1977).

\bibitem{McKay1979}
MD McKay, RJ Beckman, WJ Conover, A comparison of three methods for selecting
  values of input variables in the analysis of output from a computer code.
\newblock {\em\protect\JournalTitle{Technometrics}} \textbf{21}, 239--245
  (1979).

\bibitem{Pratt1954}
KG Pratt, WG Walker, A revised gust-load formula and a re-evaluation of {V-G}
  data taken on civil transport airplanes from 1933 to 1950, (National Advisory
  Committee for Aeronautics), Technical Report NACA Report 1206 (1954).

\bibitem{Schrenk1940}
O Schrenk, A simple approximation method for obtaining the spanwise lift
  distribution, (National Advisory Committee for Aeronautics), Technical Report
  NACA TM 948 (1940).

\bibitem{KatzPlotkin2001}
J Katz, A Plotkin, {\em Low-Speed Aerodynamics}.
\newblock (Cambridge University Press, Cambridge, UK), 2nd edition, (2001).

\bibitem{Przemieniecki1968}
JS Przemieniecki, {\em Theory of Matrix Structural Analysis}.
\newblock (McGraw-Hill, New York), (1968).

\bibitem{ResponseGT}
W Stephenson, X Mao, NA Kotov, D Owuor, {ResponseGT}: Electrical and mechanical
  response of graph networks (Software,
  \url{https://github.com/owuordickson/response-gt}) (2026) GPL-3.0, accessed 6
  November 2026.

\bibitem{Pellegrino1986}
S Pellegrino, CR Calladine, Matrix analysis of statically and kinematically
  indeterminate frameworks.
\newblock {\em\protect\JournalTitle{International Journal of Solids and
  Structures}} \textbf{22}, 409--428 (1986).

\bibitem{Chang1993}
KJ Chang, RT Haftka, GL Giles, PJ Kao, Sensitivity-based scaling for
  approximating structural response.
\newblock {\em\protect\JournalTitle{Journal of Aircraft}} \textbf{30}, 283--288
  (1993).

\bibitem{Eldred2004}
MS Eldred, AA Giunta, SS Collis, Second-order corrections for surrogate-based
  optimization with model hierarchies in {\em 10th AIAA/ISSMO Multidisciplinary
  Analysis and Optimization Conference}.
\newblock (Albany, NY), (2004) AIAA Paper 2004-4457.

\bibitem{CraigBampton1968}
RR Craig, Jr., MCC Bampton, Coupling of substructures for dynamic analyses.
\newblock {\em\protect\JournalTitle{AIAA Journal}} \textbf{6}, 1313--1319
  (1968).

\bibitem{FordFulkerson1956}
LR Ford, DR Fulkerson, Maximal flow through a network.
\newblock {\em\protect\JournalTitle{Canadian Journal of Mathematics}}
  \textbf{8}, 399--404 (1956).

\bibitem{Aurenhammer1991}
F Aurenhammer, Voronoi diagrams---a survey of a fundamental geometric data
  structure.
\newblock {\em\protect\JournalTitle{ACM Computing Surveys}} \textbf{23},
  345--405 (1991).

\bibitem{Anderson2017}
JD Anderson, Jr., {\em Fundamentals of Aerodynamics}.
\newblock (McGraw-Hill Education, New York), 6th edition, (2017).

\bibitem{Allemang2003}
RJ Allemang, The modal assurance criterion -- twenty years of use and abuse.
\newblock {\em\protect\JournalTitle{Sound and Vibration}} \textbf{37}, 14--23
  (2003).

\bibitem{Newman2005}
MEJ Newman, A measure of betweenness centrality based on random walks.
\newblock {\em\protect\JournalTitle{Social Networks}} \textbf{27}, 39--54
  (2005).

\bibitem{DoyleSnell1984}
PG Doyle, JL Snell, {\em Random Walks and Electric Networks}, Carus
  Mathematical Monographs.
\newblock (Mathematical Association of America, Washington, DC) Vol.{}~22,
  (1984).

\bibitem{Patnaik1993}
SN Patnaik, JD Guptill, L Berke, Merits and limitations of optimality criteria
  method for structural optimization, (NASA Lewis Research Center), Technical
  Report NASA TP-3373 (1993).

\bibitem{Brandes2001}
U Brandes, A faster algorithm for betweenness centrality.
\newblock {\em\protect\JournalTitle{Journal of Mathematical Sociology}}
  \textbf{25}, 163--177 (2001).

\bibitem{MSCNastran2020Linear}
MSC Software Corporation, Hexagon, {\em {MSC Nastran} 2020 Linear Static
  Analysis User's Guide} (Newport Beach, CA), (2020).

\end{thebibliography}
\end{document}